\documentclass[aps,prx,reprint,superscriptaddress,floatfix,amsmath,amssymb]{revtex4-2}

\usepackage{graphicx}
\usepackage{xcolor}
\usepackage{booktabs}
\usepackage{bm}
\usepackage[colorlinks=true,allcolors=blue!60!black]{hyperref}

\newif\iffinal
\finaltrue
\iffinal

\else

\fi

\begin{document}

\title{What machine learning learns about topological phases: gauge structure and principles of explainability}

\author{N. L. Holanda}
\email{linneuholanda@gmail.com}
\affiliation{Independent researcher, S\~{a}o Paulo, Brazil}

\author{I. E. Cunha}
\email{ivan.cunha@udesc.br}
\affiliation{Department of Biological Sciences, Santa Catarina State University (UDESC), Rua Coronel Fernandes Martins 270, Laguna, Santa Catarina 88790-000, Brazil}

\date{\today}

\begin{abstract}
Explanations of machine-learned classifiers are increasingly used to say what a model has learned about a physical system, but there is rarely a ground truth to check them against. We study a case where there is one. Decision trees trained on single real-space eigenvectors of Su-Schrieffer-Heeger (SSH) chains classify the winding number, and their feature importances concentrate on a few lattice sites~[Phys.\ Rev.\ B \textbf{102}, 054107 (2020)]. Here the input manifold is known in closed form: a bundle whose base is the physics (hopping ratio and wavenumber) and whose fibre is a gauge, the basis inside each degenerate $\pm k$ subspace. The label is constant on fibres, and exact rules classify both single eigenvectors and the gauge-invariant ground-state projector. Against this ground truth we show that the site signatures are gauge-covariant, not physical: they move with the rule that fixes the basis and vanish when the gauge is randomized, while accuracy survives. Axis-aligned learners read whichever coordinates a gauge section aligns with, and most of their errors near the phase boundary are limits of the learner, not of the input; the three ways of fixing a gauge (by rule, by changing the physics, by removing it) give explanations with different meanings; and attributions on and off the data manifold give opposite position profiles. Permutation importance, TreeSHAP, on-manifold Shapley values and neural-network gradients behave alike, but a single trained model can be sparse in any gauge, so covariance must be tested over training draws. A Chern insulator shows that one eigenvector cannot determine the label, and Laplacian positional encodings on graphs reproduce the covariance and its remedies outside physics. Predictions were registered before each experiment. We condense the results into principles and a checklist for explainability in physics.
\end{abstract}

\maketitle

\section{Introduction}
\label{sec:intro}

Machine learning has become a routine tool for classifying phases of matter, including topological phases, whose defining invariants are global properties of the wave functions~\cite{zhang2018,holanda2020}. Beyond classification, such models are increasingly read: feature importances, saliency maps and Shapley values are used to say which inputs a model relies on and, by extension, what physics it has found. Common methods include Shapley values~\cite{lundberg2017shap}, their exact form for trees~\cite{lundberg2020treeshap} and integrated gradients~\cite{sundararajan2017ig}. In physics, trained models have been read for explicit order parameters from early on~\cite{wetzel2017}, and interpretability methods for phase classification are surveyed in Ref.~\cite{dawid2025review}. Whether such a reading describes the physics, the representation of the data, or the learner is rarely testable, because the correct answer is unknown.

Ref.~\cite{holanda2020} trained decision trees on individual real-space eigenvectors of periodic SSH chains~\cite{su1979}, combined their predictions by majority vote, and recovered the phase diagrams of two SSH models. The impurity-based feature importances, read as an information entropy signature, concentrated on a few lattice sites (cells 0 and 25 of a 50-cell chain), although the chains are translation invariant and the winding number is a global property. We take these results as given and use them as a starting case with a rare property: everything about the data is known in closed form. Every eigenvector of a $\pm k$ pair is a standing wave that carries the sublattice phase $\varphi(k)=\arg h(k)$ in every unit cell, together with a gauge angle that the eigensolver fixes inside the degenerate subspace; the eigenvectors form a bundle over the physical parameters, with the gauge as fibre; and exact rules give the label from a single eigenvector or from the gauge-invariant ground-state projector.

This ground truth lets us ask what explanations of these models mean, and the answers take the form of principles that do not depend on SSH chains:
\begin{enumerate}
\item[A1] Gauge covariance is a test of physical content: an attribution on inputs with a gauge freedom is physical only if it is invariant under the gauge, or transforms as the gauge rule predicts (Sec.~\ref{sec:covariance}).
\item[A2] Explanations should be stated in invariant coordinates: the physics lives on the base of the bundle, and a learner that has learned the label has no attribution along the fibre (Sec.~\ref{sec:covariance}).
\item[A3] The learner's geometry shapes the explanation: axis-aligned learners read whatever site coordinates a gauge section happens to align with (Sec.~\ref{sec:learner}).
\item[A4] Gauge fixing comes in three kinds, by a stated rule, by changing the physics and by removing the gauge, and the explanations they produce mean different things; unstated gauge fixing can leak labels (Sec.~\ref{sec:fixing}).
\item[A5] Attributions computed off the data manifold can mislead; where the manifold is known, on-manifold attributions can be computed and compared (Sec.~\ref{sec:manifold}).
\item[A6] Data topology is not band topology: tools that measure the shape of the input cloud see the gauge and the parametrization (Sec.~\ref{sec:discussion}).
\item[A7] Splits must respect the data's redundancies, or accuracies and attributions are inflated (Sec.~\ref{sec:setup} and Appendix~\ref{app:raysplit}).
\item[A8] Learner limits and information limits can be separated by comparing learners with exact rules on the same input; the information limit is set by the unit of input, which can carry less than the label needs (Sec.~\ref{sec:learner}).
\end{enumerate}
We test them with several attribution methods and learners on the SSH chain, re-test them on a Chern insulator, whose complex gauge, larger degeneracies and two dimensions make it a test of generality (Sec.~\ref{sec:chern}), and on Laplacian positional encodings of graphs, which carry the same gauge freedom outside physics (Sec.~\ref{sec:graphs}); a longer-range SSH chain with windings up to 2 is in Appendix~\ref{app:ssh2}. The connection to the physics is the familiar one between gauge-dependent and gauge-invariant geometry: the origin dependence of the site signatures mirrors that of the Zak phase~\cite{zak1989}, and the rule a correct explanation reduces to is the position of the Wannier centre (Sec.~\ref{sec:physics}). Related questions have been asked in machine learning: whether saliency maps survive model and data randomization~\cite{adebayo2018sanity} or a constant shift of the input~\cite{kindermans2019unreliability}, and whether explanations of invariant models are invariant~\cite{crabbe2023explanation}. In graph learning the sign and basis ambiguity of Laplacian eigenvectors is well known and handled by architecture, canonicalization or augmentation (Sec.~\ref{sec:graphs}), but we found no study of what attributions on gauge-dependent inputs mean, or of a ground truth to check them against. We also check the attribution methods on an input without gauge freedom, where the learner's rule is known from its behaviour (Sec.~\ref{sec:covariance}), and measure the shape of the input clouds with persistent homology (Sec.~\ref{sec:discussion}).

\section{A system with known ground truth}
\label{sec:setup}

\subsection{Model and data}

We consider periodic chains of $L$ unit cells with sublattices $A$ and $B$, sites ordered $A_0,B_0,A_1,B_1,\dots$, and the Hamiltonian
\begin{equation}
H = \sum_{n=0}^{L-1} \left( t_1\, c^\dagger_{A,n} c_{B,n} + t_2\, c^\dagger_{A,n} c_{B,n+1} + \text{H.c.} \right),
\label{eq:ssh1}
\end{equation}
with $n+1$ taken modulo $L$, the convention of Ref.~\cite{holanda2020} (it differs from the textbook placement of $t_2$ on the $B_n$--$A_{n+1}$ bond by a relabeling of sites within each cell). The Bloch Hamiltonian is off-diagonal with
\begin{equation}
h(k) = t_1 + t_2 e^{ik} = |h(k)|\, e^{i\varphi(k)},
\label{eq:hk}
\end{equation}
$k = 2\pi q/L$, and the winding number of $h(k)$ around the origin is $W=1$ for $|t_2|>|t_1|$ and $W=0$ for $|t_2|<|t_1|$~\cite{asboth2016}. As in Ref.~\cite{holanda2020} we use $L=50$ (100 sites) and an $81\times81$ grid of $(t_1,t_2)$ on $[-2,2]^2$; labels are the exact winding numbers, and the 161 gapless grid points are excluded.

\begin{figure*}[t]
\includegraphics[width=0.85\textwidth]{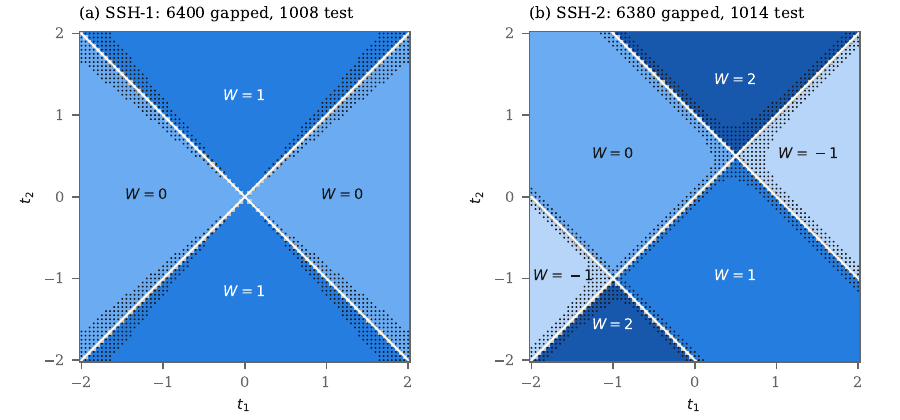}
\caption{\label{fig:phase}Phase diagrams on the $81\times81$ grid ($L=50$, periodic), coloured by the exact winding number $W$ (the same $W$ in the same colour in both panels). White lines: phase boundaries, where the gap closes; grey: gapless grid points, excluded. Black dots: the near-boundary test set. (a) SSH-1, $h(k)=t_1+t_2e^{ik}$; the test set is the rays of smallest relative gap. (b) SSH-2 (Appendix~\ref{app:ssh2}), boundaries $t_1=t_2$, $t_1+t_2=1$ and $t_1+t_2=-2$; the test set is the points of smallest gap. Plotted by a script written with AI assistance (see the AI Use Disclosure).}
\end{figure*}

The learners are trained on individual eigenvectors (each of the $2L$ eigenvectors of a Hamiltonian is one sample labeled by its $W$) and classify a Hamiltonian by majority vote; inputs with one sample per Hamiltonian (the projector, the bond amplitudes) are introduced below. Each round trains on 10\% of the Hamiltonians away from the phase boundary and evaluates on the rest (validation) and on a near-boundary test set. Since $H$ and $cH$ share eigenvectors for any $c\neq0$, the eigenvectors depend only on the ray of $(t_1,t_2)$, and the 6400 gapped grid points hold only 1958 distinct eigenvector sets. All splits are therefore by rays (principle A7; Appendix~\ref{app:raysplit}). The test set consists of the rays with the smallest relative gap $\min_k|h(k)|/\max_k|h(k)|$ (1008 Hamiltonians on 344 rays, relative gap $\le 0.097$) [Fig.~\ref{fig:phase}(a)]. The entropy signature is the impurity-based feature importance of each site, normalized and averaged over rounds. We report accuracies per eigenvector and per Hamiltonian (after the vote), on validation (away from the boundary) and on the near-boundary test set.

In the NumPy solver's basis, the protocol gives the signature of Ref.~\cite{holanda2020}, with its two dominant peaks at cells 0 and 25 [Fig.~\ref{fig:signatures}(a)], per-eigenvector validation accuracy 0.970 and per-Hamiltonian test accuracy 1.000. This is our starting case.

All data, models, attribution methods and numerical checks in this paper were produced by code written and run with an AI coding agent under the authors' direction (see the AI Use Disclosure); the code is verified by a test suite and by the exact rules of Sec.~\ref{sec:why}, which give the correct label for every input (Appendix~\ref{app:code}).

\subsection{Eigenvectors, invariants and exact rules}
\label{sec:why}

A $\pm k$ pair at energy $\pm|h(k)|$ spans the real standing waves
\begin{equation}
\psi_A(n) = r\cos(kn+\beta), \quad \psi_B(n) = \epsilon\, r\cos\big(kn+\beta-\varphi(k)\big),
\label{eq:standing}
\end{equation}
with $\epsilon=\operatorname{sgn}E$, $r=1/\sqrt{L}$, and an arbitrary offset $\beta$; the orthogonal partner has $\beta+\pi/2$. The offset $\beta$ and an overall sign are the gauge: an eigensolver returns some $\beta(k;t_1,t_2)$ and a sign for each vector. The physical content is the relative phase $\varphi(k)$ between the sublattices, present in every unit cell.

Each eigenvector with $k\neq0,\pi$ determines $W$ on its own: Eq.~\eqref{eq:hk} gives $t_2/t_1=\sin\varphi/\sin(k-\varphi)$. Three bilinears do not depend on $\beta$, the sign or a translation, and so are the same in every gauge:
\begin{equation}
\begin{aligned}
c&=N_A^{-1}\textstyle\sum_n\psi_A(n)\psi_A(n+1)=\cos k,\\
p&=N_A^{-1}\textstyle\sum_n\psi_A(n)\psi_B(n)=\epsilon\cos\varphi,\\
q&=N_A^{-1}\textstyle\sum_n\psi_A(n)\psi_B(n+1)=\epsilon\cos(k-\varphi),
\end{aligned}
\label{eq:bilinears}
\end{equation}
with $N_A=\sum_n\psi_A(n)^2$, and $t_2/t_1=(q-cp)/(p-cq)$. The comparison $|q|>|p|$ gives $W$ exactly on every eigenvector with $k\neq0,\pi$ (0.981 of all eigenvectors, the per-eigenvector ceiling). Two neighbouring cells suffice to compute it. The nondegenerate $k=0,\pi$ states carry no information on $W$.

For a whole Hamiltonian, the ground-state projector $P=\sum_{E<0}|\psi\rangle\langle\psi|$ does not depend on the basis inside any degenerate subspace. Its $AA$ and $BB$ blocks are $I/2$ by chiral symmetry, and in the clean chain $W=1$ exactly when $|P(A_n,B_{n+1})|>|P(A_n,B_n)|$, i.e., when the occupied band's Wannier centre sits on the $t_2$ bond. With bond disorder the label is $W=[\Lambda>0]$, $\Lambda=\langle\ln|t_{2,n}|\rangle-\langle\ln|t_{1,n}|\rangle$, and summing $|P(A_n,B_{n+1})|-|P(A_n,B_n)|$ over cells gives a rule that needs no training and is exact on the clean chain (per-Hamiltonian accuracy 0.995, 0.975, 0.900 at $\delta=1$, 2, 4). (E10, all eligible Hamiltonians).

\subsection{The bundle picture}
\label{sec:bundle}

The data form a bundle. The base is the physics: the ray $t_2/t_1$ and $k$ (with disorder, also the pattern). The fibre over each base point is the gauge, the $O(2)$ rotation inside the $\pm k$ pair and the sign. The label is constant on fibres. A consistent gauge chooses a section, one point per fibre; random rotations spread the data over the whole fibre. $P$ is a function on the base only.

The geometry is explicit (Appendix~\ref{app:geometry}). The input space splits into orthogonal four-dimensional blocks $V_q$, one per wavenumber. The eigenvectors at wavenumber $q$ form a flat torus in $V_q$ with sublattice phases $(\alpha_A,\alpha_B)$. The fibre is the diagonal direction $\sigma=\alpha_A+\alpha_B$ and the base the anti-diagonal $\Delta=\alpha_A-\alpha_B=\varphi+\pi[\epsilon=-1]$; the label is a function of $\Delta$ alone, constant on stripes parallel to the fibre with boundaries at $\Delta=k/2+j\pi/2$. The parity gauge (Sec.~\ref{sec:fixing}) is the horizontal section, and the fibre component of a section's velocity along the ray angle $\theta$ is minus the Berry connection $A_\theta$. Translations by $m$ cells act as a discrete subgroup of the fibre, $\beta\to\beta+km$, with $L/\gcd(q,L)$ points per orbit.

\begin{figure*}[t]
\includegraphics[width=\textwidth]{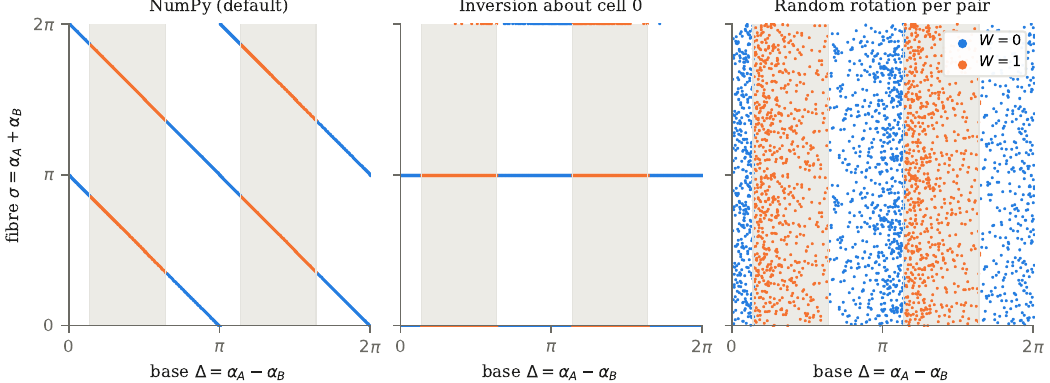}
\caption{\label{fig:bundle}The bundle at one wavenumber ($L=50$, $q=7$), from SSH-1 eigenvectors of 720 rays $(t_1,t_2)=(\cos\theta,\sin\theta)$, both bands, in the coordinates $\Delta=\alpha_A-\alpha_B$ (base) and $\sigma=\alpha_A+\alpha_B$ (fibre) of the two sublattice standing waves. Shaded: the stripes where $|\sin\Delta|>|\sin(k-\Delta)|$, which coincide with $W=1$ on every eigenvector; colours give the exact $W$ of each ray. NumPy's default eigenvectors lie on the anti-diagonal section $\alpha_B\in\{0,\pi\}$; the inversion gauge about cell 0 is the horizontal section $\sigma\in\{0,\pi\}$; random rotations fill the fibre. The label depends on $\Delta$ only. Plotted by a script written with AI assistance (see the AI Use Disclosure).}
\end{figure*}

Figure~\ref{fig:bundle} shows the torus at one wavenumber with real eigenvectors in three gauges.

\section{Gauge covariance and invariant coordinates (A1, A2)}
\label{sec:covariance}

We repeated the protocol in gauges derived from the same eigenvectors (Table~\ref{tab:gauges}): random signs; a translation of every eigenvector by 7 cells; complete gauge fixings by Gram-Schmidt anchoring at site $A_0$ and by inversion symmetry about cell $c$ ($A_{c+m}\leftrightarrow B_{c-m}$, signs fixed at $A_c$); an independent random translation per Hamiltonian; and a Haar-random rotation inside every degenerate subspace. We also regenerated the eigenvectors with the LAPACK \texttt{ev} and \texttt{evr} drivers, which agree with NumPy's in only 8--9\% of the eigenvectors.

\begin{table}[t]
\caption{\label{tab:gauges}SSH-1 signatures and accuracies across gauges (all sites, 100 rounds, ray split). The per-Hamiltonian validation accuracy is 0.984 in every case (0.995 for random rotation); the misses are the flat-band rays $t_1t_2=0$, single rays whose eigenvectors carry no information on $W$. Top-6 share: fraction of total importance carried by the six most important sites.}
\begin{ruledtabular}
\begin{tabular}{lcccc}
Gauge & val eig & test ham & top-6 & peak sites \\
\hline
NumPy (default)    & 0.970 & 1.000 & 0.67 & 53, 50, 49, 0 \\
LAPACK \texttt{ev} & 0.950 & 0.974 & 0.60 & 50, 0, 51, 3 \\
LAPACK \texttt{evr}& 0.928 & 0.975 & 0.57 & 0, 53, 50, 1 \\
random sign        & 0.960 & 0.988 & 0.62 & 0, 50, 3, 1 \\
shift 7 cells      & 0.970 & 1.000 & 0.67 & 67, 64, 63, 14 \\
anchor $A_0$       & 0.962 & 0.974 & 0.78 & 1, 0, 5, 97 \\
parity, $c=0$      & 0.962 & 0.983 & 0.79 & 0, 96, 4, 24 \\
parity, $c=10$     & 0.962 & 0.981 & 0.79 & 20, 16, 24, 44 \\
random shift       & 0.923 & 0.955 & 0.10 & --- \\
random rotation    & 0.908 & 0.940 & 0.08 & --- \\
\end{tabular}
\end{ruledtabular}
\end{table}

\begin{figure*}[t]
\includegraphics[width=\textwidth]{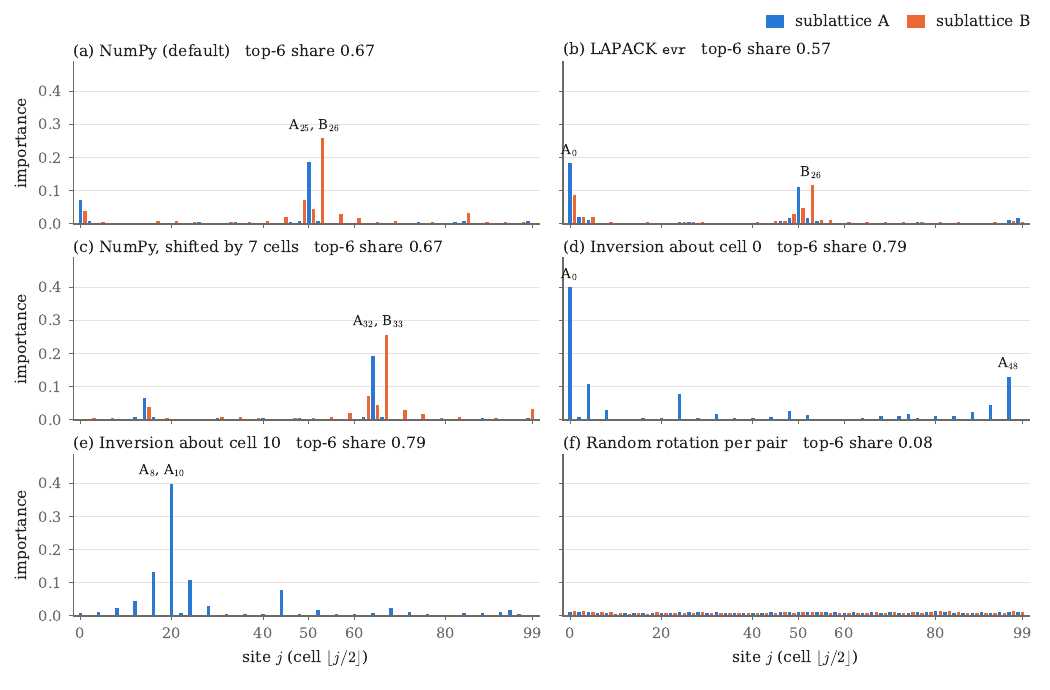}
\caption{\label{fig:signatures}Entropy signatures of SSH-1 (50 cells, all sites, mean normalized importance over 100 rounds, ray split) in six gauges of the same Hamiltonians. Sites $j=2n$ ($A_n$) and $j=2n+1$ ($B_n$). (a) NumPy, the pattern of Ref.~\cite{holanda2020}: peaks at cells 0 and 25. (b) LAPACK \texttt{evr}: a different basis, same anchor cells. (c) Every eigenvector of (a) translated by 7 cells: every peak moves by 14 sites. (d), (e) Bases fixed by inversion about cells 0 and 10: the top peak sits at the inversion centre and the pattern moves rigidly with it. (f) Haar-random rotation inside every degenerate pair: the signature is flat, while the ensemble still classifies almost every Hamiltonian correctly (Table~\ref{tab:gauges}). The two largest peaks are labeled. Other attribution methods in the same gauges: Fig.~\ref{fig:methods}. Plotted by a script written with AI assistance (see the AI Use Disclosure).}
\end{figure*}

\begin{figure*}[t]
\includegraphics[width=\textwidth]{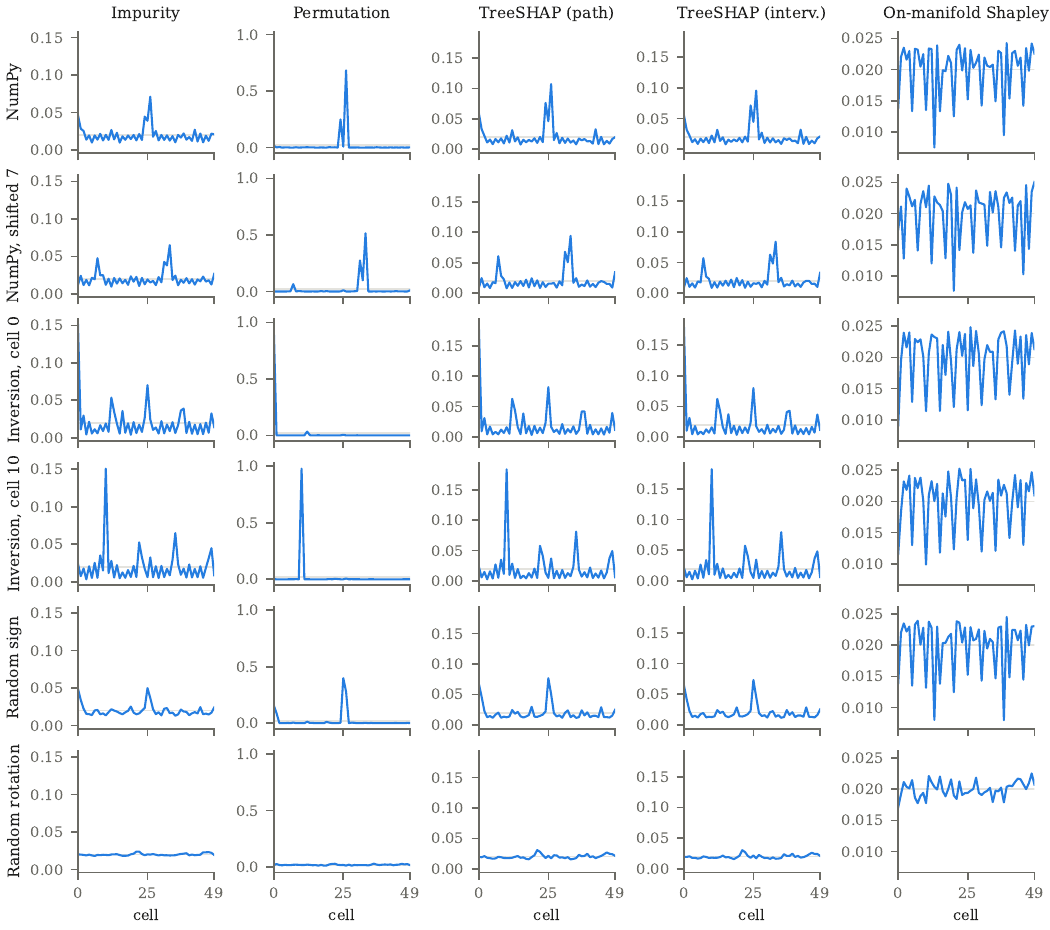}
\caption{\label{fig:methods}Attribution methods (columns) in six gauges (rows): per-cell shares ($A$ and $B$ sites summed, normalized, mean over 5 rounds) for a 25-tree forest on SSH-1 eigenvectors (50 cells, 10\% training), and on-manifold Shapley values of the exact label (last column; note its scale). Grey: the uniform share $1/50$. The four off-manifold methods peak at the same cells in every gauge (permutation importance most concentrated), move with the gauge rule (shift, inversion centre) and are flat under random rotation. On-manifold values vary far less (0.008--0.025 per cell) and are flattest under random rotation: they describe the data and the label, not the learner (Sec.~\ref{sec:manifold}). Plotted by a script written with AI assistance (see the AI Use Disclosure).}
\end{figure*}

The signature is sparse in every gauge fixed by a consistent rule anchored to a site or an inversion centre (top-6 share 0.57--0.79) and flat when the gauge is randomized per Hamiltonian (0.08--0.10), while the ensemble accuracy barely changes (per-Hamiltonian test accuracy 0.94--1.00 in all of them). The same holds for permutation importance and for path-dependent and interventional TreeSHAP (Fig.~\ref{fig:methods}). It transforms rigidly: a 7-cell translation moves every peak by 14 sites, and moving the inversion centre from cell 0 to cell 10 moves every peak by 20 sites. The three eigensolvers, despite returning different bases, all put the peaks at cells 0 and 25 (Sec.~\ref{sec:fixing} explains why). The signature is therefore neither a property of the physical lattice nor arbitrary: it is gauge covariant (A1). Figure~\ref{fig:signatures} shows six of these signatures.

\emph{What the trees compute.} None of the trees learns the invariant rule of Eq.~\eqref{eq:bilinears}. Rotating each validation eigenvector by a random angle inside its $\pm k$ pair leaves $(c,p,q)$ and $W$ unchanged and moves only the gauge. In a consistent gauge (the solver's basis, with or without random signs, or the inversion gauge) the trees are almost perfect on the informative eigenvectors (error rate 0.15--0.5\% for $k\neq0,\pi$); after the rotation their accuracy falls to 0.66 (solver basis) and 0.499 (inversion gauge). They read sites whose meaning the gauge convention fixes, which is why their signatures are sparse. Trees trained under random rotations, with about 2000 leaves against about 40 in the inversion gauge, are right on about 94\% of almost every gauge orbit but change their prediction for 10.4\% of the eigenvectors under a rotation, close to the 11.9\% expected if errors were independent of the position on the orbit: their function depends on the gauge, although their accuracy does not.

\emph{Invariant coordinates.} Trained on the invariants instead, trees on $(c,p,q)$ or on $(p,q)$ alone reach 0.977--0.978 per eigenvector on validation in every gauge, and also classify the flat-band rays (per-Hamiltonian validation 1.000 instead of 0.984). On $P$, the gauge is removed altogether: $P$ from NumPy, \texttt{evr} and randomly rotated eigenvectors agrees to $5\times10^{-14}$, the trees have three leaves and classify the clean chain perfectly, on validation and near the boundary, and the signature has no position structure. All weight is on the intracell and intercell bonds (0.48 and 0.52), spread over the cells (largest cell share 0.037, uniform 0.02). This is the explanation in invariant coordinates (A2): the learner reads the Wannier-centre bond.

\emph{The vote is not a winding integral.} If the vote over eigenvectors computed the discretized winding, its transition across the boundary would sharpen with $L$ (the discretized winding's mean deviation from the label over the test rays falls from 0.066 at $L=50$ to 0.007 at $L=110$). The votes do not sharpen: logistic fits in $\ln|t_2/t_1|$ give widths 0.090 and 0.084 at $L=50$ and 110 in the NumPy gauge (0.095 and 0.088 in the inversion gauge; prediction registered before the runs). The vote averages many individually sufficient estimates of $W$.

\emph{Other attribution methods.} The covariance is not a property of impurity importance. We repeated the analysis with permutation importance, path-dependent and interventional TreeSHAP and on-manifold Shapley values, for single trees and for 25-tree forests (5 rounds; predictions registered before the runs). Under a 7-cell shift and a move of the inversion centre from cell 0 to cell 10, every method's profile transforms as the gauge rule predicts (cosine with the transformed profile 0.974--0.999 in all 22 cases). In the parity gauge every method and both learners put their top site at $A_0$, and in the NumPy gauge at cells 25 and 26. With random signs, cells 0 and 25 are tied for every method (shares 0.19--0.25 each), the antipodal equivalence of Sec.~\ref{sec:fixing}, and the methods break the tie differently.

\emph{One model is not enough.} Under random rotation the forest's profiles are flat for every method (top-6 share 0.07--0.10), but a single tree's are not: in each round one tree's top-6 share is 0.37--0.54 (impurity) and 0.51--0.70 (permutation), comparable to the parity gauge's 0.80, at sites that change from round to round. Averaged over five rounds the share falls to 0.18--0.26, and over 100 rounds to 0.08 (Table~\ref{tab:gauges}). We had registered a bound of 0.15 for the five-round average, taken from the 100-round value; it fails for the tree. The lesson is general: with no gauge convention at all, one model's attribution can look as sparse as a gauge-fixed one. Gauge covariance and flatness are properties of the attribution's distribution over training draws, and A1 has to be tested on replicates, not on one trained model.

\emph{Redundancy.} On $P$, all methods agree on the bond ranges (cosine $\ge0.999$; mass on $r=0,1$ of 1.00 for trees and 0.81--0.86 for forests), except permutation importance of the forest, which is zero for every feature in every round although the forest is perfect: each tree splits on one bond of a different cell, so permuting any single feature flips at most one of 25 votes. Permutation importance reports a model that uses redundant features as using nothing.

\emph{Neural networks: gradients on the fibre.} For a differentiable model the geometry of Sec.~\ref{sec:bundle} gives a direct test of A2. At each eigenvector the torus has two tangent directions, the fibre ($\hat e_\beta$, which moves the gauge) and the base ($\hat e_\Delta$, which moves the physics), and the fraction of the gradient's tangent part along the fibre measures how much the model's output depends on the gauge. We trained an MLP and two small transformers over the 50 cells, one with absolute and one with circular relative positions, at 10\% training, three seeds each (predictions registered before the runs). All nets reach 0.94--0.97 per eigenvector on validation (the absolute transformer under random rotation 0.82, two of three seeds stalling at 0.75) and are perfect per Hamiltonian except on the flat-band rays, which no training split contains (validation 0.978--0.989 with them, 1.000 without). Nets trained without a gauge convention have no fibre component: the median fibre fraction is 0.007 for the MLP trained under random rotation, 0.004 for an MLP trained in the parity gauge with fresh random rotations as augmentation, and at most 0.001 for the relative transformer in every gauge. Nets trained in a consistent gauge have one: 0.50 and 0.44 (MLP, absolute transformer) with random signs, 0.16 and 0.20 in the parity gauge, below the 0.2 we had registered. Rotating validation eigenvectors inside their pair confirms that the fibre fraction tracks the model's function: accuracy falls by 0.39 and 0.28 for the plain MLP and the absolute transformer trained in the parity gauge, and by at most 0.003 for the augmented MLP and the relative transformer.

\emph{Decodable is not used.} The fibre coordinate stays in the networks' representations even when the output ignores it. A nearest-neighbour probe recovers $(\cos\sigma,\sin\sigma)$ from the input with $R^2=0.98$, and from the last hidden layer of the MLP trained under random rotation with $R^2=0.92$ (augmented MLP 0.91, plain MLP in the parity gauge 0.89), although that MLP's output has fibre fraction 0.007. We had predicted that gauge-independent training would remove the fibre from the last layer ($R^2\le0.3$); only the relative transformer, whose pooled representation is translation invariant, does so ($R^2\approx0$). A probe measures what a representation contains, not what the model uses; the gradient on the known fibre direction measures use.

\emph{No readable rule.} On disordered bond amplitudes $H$ ($\delta=2$, 50\% training) an MLP reaches 0.942 per Hamiltonian on validation, close to the summed rule's 0.962, but not by computing it: its elasticities $t\,\partial f/\partial t$ have the rule's sign on only 0.70 ($t_2$) and 0.69 ($t_1$) of the bonds, vary over cells (coefficient of variation 0.4) and grow with $|t|$ (median Spearman 0.63), where the summed-log rule has constant elasticity. The net overfits within its first epoch, so this is a statement about an early-stopped net on 2500 training Hamiltonians, not about what an MLP can represent. 

\emph{A positive control.} An attribution method can be checked only where the rule a model uses is known independently of the method. We use the input of Ref.~\cite{zhang2018}, the normalized Bloch Hamiltonian $h(k)/|h(k)|$ at $L=50$ points, which has no gauge freedom, and identify each learner's rule by its behaviour on two kinds of conflict input before reading any attribution (predictions registered before the runs). One reverses $h$ at $k=\pi$; the other adds a $2\pi$ twist to the phase over nine points away from $k=0,\pi$, which changes $W$ and leaves $h(0)$ and $h(\pi)$ unchanged. On general chiral Hamiltonians, $h(k)=\sum_{j=-2}^{2}c_je^{ijk}$ with $W\in\{-2,\dots,2\}$, the network of Ref.~\cite{zhang2018} and a pooled variant whose output is a sum of local terms $g_n$ over neighbouring pairs reach accuracy 1.000 on validation and 0.998--1.000 near gap closings, and both follow the twist on every input: they compute the winding. The pooled network's local term is the winding density, but only up to a coboundary: $g_n=a\,\Delta\theta_n+F(\theta_{n+1})-F(\theta_n)+c$ fits with $R^2=0.998$ and $a=0.159\approx1/2\pi$, against $0.887$ without $F$. The $F$ term drops out of every closed sum, so the training data do not fix it, and the model's own exact decomposition carries a gauge freedom. An exact winding computer has zero gradient on the data, since $W$ is constant on connected regions of input space; in the trained network, the gradients of neighbouring local terms largely cancel (median ratio 0.21 of the summed to the separate gradient norms, against 0 for an exact telescoping sum and about 0.64 for independent terms). Shapley values over the 50 points agree with those of the exact discrete winding under the same background and permutations (median cosine 0.84 and 0.87), while gradient $\times$ input and integrated gradients agree less (0.68--0.72). We had registered a gap of at least 0.2; it is 0.12--0.19. On SSH-1 inputs alone, our registered expectation, taken from Ref.~\cite{zhang2018}, was that learners read the inversion-symmetric points $k=0,\pi$; none do. On our grid, which covers all signs of $(t_1,t_2)$, the phase at any single point other than $k=0,\pi$ already determines $W$ (we checked this after the runs), and the learners behave as readers of such points: the network of Ref.~\cite{zhang2018} (four of five runs; the fifth collapsed to a constant output) and a 25-tree forest ignore both the reversal at $k=\pi$ and the twist, while the pooled network and a single tree ignore the reversal but follow the twist on part of the inputs (0.22--0.54 and 0--0.47 of them). The attributions agree with this behaviour: no method puts more than 0.03 of its weight on $k=0,\pi$ (0.04 uniform). Behaviour and attributions agree wherever the rule could be identified; the learner's rule followed the simplest exact rule in its input coordinates (A3), and on SSH-1 that is not the winding.

\section{The learner's geometry (A3, A8)}
\label{sec:learner}

\emph{Axis alignment.} In the inversion gauge about cell 0, the two amplitudes $\psi_A(0)$ and $\psi_A(12)$ determine $W$ on every eigenvector with $k\neq0,\pi$, including the near-boundary set: the nearest of the closed-form curves of Eq.~\eqref{eq:parity} has the right label on all of them. A tree on these two numbers agrees with that rule on 0.998 of the validation eigenvectors but only 0.73 of the test ones; a nearest-neighbour classifier on the same two numbers (one neighbour, Euclidean) reaches 0.969 near the boundary and 1.000 on validation. The bond amplitudes $(t_{1,n},t_{2,n})$ of the clean chain show the same effect more strongly. They are gauge invariant and $|t_2|>|t_1|$ decides $W$ exactly, yet trees on them reach only 0.668 near the boundary, because the classes fill a plane separated by a diagonal, which axis-aligned splits approximate by a staircase built away from it; one nearest neighbour raises this to 0.920. Trees on $P$ succeed (1.000) because $P$ depends only on the ray, a one-parameter family along which a threshold extrapolates. Gauge invariance removes the arbitrariness of a signature, but whether a learner generalizes to the boundary depends on how the class boundary lies in its input coordinates (A3). We had registered a prediction that the crossing curves of opposite label on the parity plane would cost at least 10\% near the boundary even for nearest neighbours; they cost 3\%.

\begin{figure*}[t]
\includegraphics[width=\textwidth]{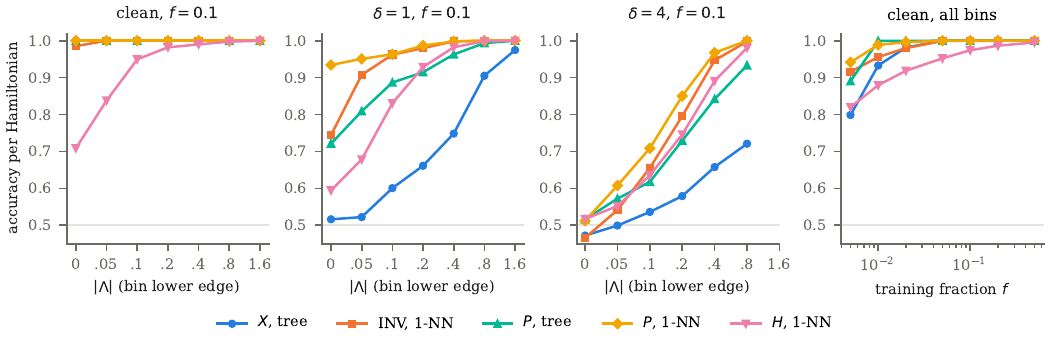}
\caption{\label{fig:difficulty}Difficulty curves (SSH-1, 50 cells, random signs, 10 rounds): accuracy per Hamiltonian against $|\Lambda|=|\ln|t_2/t_1||$ (bins by lower edge; clean) or its disordered analogue (bins with fewer than 50 Hamiltonians omitted), at training fraction $f=0.1$, and overall accuracy against $f$ on clean data. Inputs: eigenvectors $X$ (tree, ensembled per Hamiltonian), invariant coordinates (1-NN), projector rows $P$ (tree, 1-NN), bond amplitudes $H$ (1-NN). Plotted by a script written with AI assistance (see the AI Use Disclosure).}
\end{figure*}

\emph{Difficulty and limits.} Accuracy against the distance to the boundary, $|\Lambda|$, separates what an input holds from what a learner extracts (Fig.~\ref{fig:difficulty}). On clean data every input but $H$ is perfect beyond $|\Lambda|=0.1$ at 10\% training, and 1-NN on bond amplitudes $H$ drops to 0.71 in the bin nearest the boundary. Disorder makes single eigenvectors hard first: at $\delta=1$ the eigenvector tree, ensembled per Hamiltonian, is at chance near the boundary (0.52) and reaches 0.97 only beyond $|\Lambda|=1.6$, while 1-NN on $P$ stays at 0.93 or more in every bin. Whether a shortfall belongs to the learner or to the input is a question about the input's Bayes accuracy, the accuracy of the best function of it, which is tied to the conditional entropy $H(W\,|\,\text{input})$ by Fano's inequality. Rules computed from the input bound it from below. On $H$ the label is itself such a rule, the sign of $\overline{\ln|t_2|}-\overline{\ln|t_1|}$, so the Bayes accuracy is 1 at every strength; on $P$ a sum over cells gives at least 1.000, 0.995, 0.975 and 0.900 at $\delta=0.3$, 1, 2 and 4. One cell holds much less: the one-cell rule on $H$ reaches 0.951, 0.850, 0.733 and 0.592. The learners lie in between, and since the rules are lower bounds, each gap below them is a lower bound on a learner limit. At 50\% training the best learner stays 0.072 and 0.145 below the summed rule on $H$ at $\delta=2$ and 4, and 0.105 below it on $P$ at $\delta=4$, but only 0.025 on $P$ at $\delta=2$, where nearest neighbours nearly exhaust what $P$ is known to hold. At $\delta\le2$ the $H$ tree's accuracy over $|\Lambda|$ follows the one-cell rule to within 0.03, although the registered claim that it reads a single cell failed on its other clauses (Appendix~\ref{app:tables}).

\emph{The unit of input.} Whether a learner can succeed is decided before any learning, by what one input contains. Count the independent constraints one input places on the parameters that determine the label, and compare with their number. An SSH-1 eigenvector at $k\neq0,\pi$ fixes the ray $t_2/t_1$, the only parameter the label depends on, so one eigenvector decides $W$ and a vote over eigenvectors is harmless. In the Chern insulator of Sec.~\ref{sec:chern} the label depends on two parameters, $m$ and $t_y$, and an eigenvector gives one equation: its raw amplitudes determine its band and $M(\bm k)=m+\cos k_x+t_y\cos k_y$ exactly, a line in the parameter plane, and no transformation of that eigenvector yields a second equation. Away from accidental degeneracies, the degenerate subspace that contains the eigenvector depends on the parameters only through $M(\bm k)$: it is spanned by plane waves $e^{i\bm k'\cdot\bm r}u(\bm k')$ over the orbit $\{(\pm k_x,\pm k_y)\}$, and $u(\bm k')$ depends only on $\hat{\bm d}(\bm k')=(\sin k_x',\sin k_y',M)/|\bm d|$, with the same $M$ and $|\bm d|$ on the whole orbit. So the gauge-invariant content of one eigenvector, and its content in any gauge fixed by a rule on that subspace, is the single equation $m+t_y\cos k_y=M(\bm k)-\cos k_x$; two bilinears read it off, $\sum_{\bm r}\psi_{\bm r}^\dagger\sigma_z\psi_{\bm r}=sM/|\bm d|$ for band $s$ and a bond current proportional to $s\sin^2k_x/|\bm d|$. (A solver's default basis is not such a rule and can carry more, as the sign leak of Sec.~\ref{sec:fixing} shows.) With a uniform prior, no learner can exceed 0.605 per eigenvector (majority class 0.504), and the hard vote of the 2020 protocol reaches only 0.622 per Hamiltonian with Bayes-optimal per-eigenvector predictions, because the 200 eigenvectors carry only six distinct lines and a majority of the lines' opinions is not their intersection; averaging posteriors reaches 0.808. The vote of other predictors is not bounded by that number (a tree in Sec.~\ref{sec:chern} reaches 0.75), but no per-eigenvector learner we trained came close to the exact per-Hamiltonian rule (Sec.~\ref{sec:chern}: at most 0.78 per Hamiltonian on validation, by averaging an MLP's class probabilities, against 1.000). Two eigenvectors with different $k_y$ fix both parameters and the label exactly. The missing information is therefore not a missing feature but a missing second input: the raw real-space data contain everything per Hamiltonian, and inputs that span the Hamiltonian, the projector $P$ or a set of eigenvectors combined by a gauge-invariant model, can be exact. The same count applies outside physics whenever the data are cut into units smaller than the object the label belongs to, such as nodes of a graph or patches of an image: if one unit constrains fewer degrees of freedom than the label depends on, per-unit accuracy is capped and voting over units does not in general recover the rest.

\emph{Single-site features and blind subsets.} In the parity gauge, the amplitude at the inversion centre reads $|\cos(\varphi/2)|$ or $|\sin(\varphi/2)|$ directly, but carries no information on $k$: alone it gives 0.65, and one partner site $A_{c+m}$ supplies $k$ through $km$ (two sites 0.978, all sites 0.978). Partners at distances that share a large factor with $L$ alias the wavenumbers and fail (0.63--0.69 for $\gcd(m,L)\ge5$). Feature subsets can be blind by construction: one subset of four DST components used in Ref.~\cite{holanda2020} vanishes identically on 38 of the 100 eigenvectors of every Hamiltonian, in any gauge, so its ensemble accuracy is set by the gauge (per-Hamiltonian validation 0.50 under random rotation, 0.64--0.83 for the solvers, 0.985 in the inversion gauge; Appendix~\ref{app:tables}).

\emph{Architecture and attention.} A transformer with circular relative positions is translation equivariant, and translations act on every eigenvector as rotations along its fibre ($z_s\to z_s e^{-ikm}$ for a shift by $m$ cells). Its gradient has no fibre component in any gauge (fibre fraction $\le0.001$, Sec.~\ref{sec:covariance}), and a random rotation inside each pair costs it 0.003. Where it loses most, the translation orbit is coarsest: the largest per-wavenumber drop is at $q=20$, 20 and 10 for the three seeds, where a translation reaches only $L/\gcd(q,L)=5$ points of the fibre. The architecture does what augmentation does, by construction. Attention, read as an attribution, did not follow the gauge as the tree signatures do: in the parity gauge the absolute transformer's most attended cells are 2, 48, 16, 38 and 34, not the inversion cell or its antipode, and under random rotation it is nearly but not exactly flat (largest share 0.030, uniform 0.02). Attention agrees with integrated gradients over cells (Spearman 0.93, 0.90 and 0.89 in the parity, random-sign and random-rotation gauges), against our registered expectation that it would not. Under random rotation the data prefer no cell, so the shared structure belongs to the model; the most attended cells come in pairs 25 cells apart, consistent with translation by $L/2$ multiplying every eigenvector by $(-1)^q$. Two attributions that agree may both describe the learner: agreement between methods is not evidence about the data (A5).

\section{Gauge fixing (A4)}
\label{sec:fixing}

\subsection{By a stated rule}
\label{sec:inversion}

Requiring the eigenvectors of each $\pm k$ pair to be even or odd under $A_{c+m}\leftrightarrow B_{c-m}$ fixes $\beta = \varphi(k)/2 - kc + j\pi/2$ in Eq.~\eqref{eq:standing}, $j\in\{0,1\}$, so that
\begin{equation}
\begin{aligned}
\psi_A(c+m) &= \frac{\sigma}{\sqrt{L}}\cos\!\Big(km+\frac{\varphi(k)}{2}+\frac{j\pi}{2}\Big),\\
\psi_B(c+m) &= \frac{\epsilon\sigma}{\sqrt{L}}\cos\!\Big(km-\frac{\varphi(k)}{2}+\frac{j\pi}{2}\Big),
\end{aligned}
\label{eq:parity}
\end{equation}
with $\sigma=\pm1$ set by the sign rule; the nondegenerate states at $k=0,\pi$ are $\pm(-1)^{qm}/\sqrt{2L}$. Equation~\eqref{eq:parity} holds to $2\times10^{-13}$ for all 30\,000 eigenvectors of 300 random grid points away from the flat-band lines. At the inversion centre ($m=0$) the $k$-dependent phase vanishes, and that site is the top peak. The explanation is valid relative to the rule: change $c$ and the signature moves with it [Figs.~\ref{fig:signatures}(d), (e)].

The default solvers also follow a rule, but an unstated one. NumPy chooses $\beta=0$ and $\pi/2$ exactly (all of 28\,800 vectors within $10^{-2}$ rad), i.e., the basis $\cos(kn)$, $\sin(kn)$ on sublattice $A$, anchored at $A_0$ independently of $\varphi(k)$. In this gauge sublattice $A$ carries only $k$ (any single $A$ site classifies at the majority baseline), and three sites at the anchor cell suffice: $A_0$ identifies the vector, $B_0$ reads $\varphi$ and $B_1$ reads $k-\varphi$ (0.984 against 0.988 with all sites). The antipodal peak at cell 25 follows from translation by half the chain, which acts on every eigenvector as $e^{ikL/2}=(-1)^q$ in any gauge, so cell 25 carries cell 0's values times $(-1)^q$. Six predictions registered before generating chains of 51, 70, 90 and 110 cells confirm the mechanism: the antipodal peak follows $L/2$ and disappears for odd $L$, where the weight returns to $A_0$, $B_0$, $B_1$ (Appendix~\ref{app:tables}).

\subsection{By changing the physics}
\label{sec:disorder}

Chiral bond disorder of strength $\delta$ splits every $\pm k$ pair, so the eigenvectors become unique up to sign. Weak disorder ($\delta=10^{-3}$) acts as a gauge rule set by the disorder pattern: with neutralized signs a fixed pattern gives a signature that is reproducible across solvers and sign draws (cosine 0.88), broad (top-6 share 0.19--0.23) and accurate (per-eigenvector validation 0.975--0.976), and translating the pattern by 7 cells translates the signature by 7 cells (cosine 0.997). A consistent gauge is thus not enough for a sparse signature: the disorder fixes $\beta(k)$ through the pattern's Fourier phases at $2k$, which are not of the form $\text{const}-kc$, so no single site reads $\varphi(k)$ for all $k$.

At moderate and strong disorder ($\delta=0.3$, 1, 2, 4, a new pattern per Hamiltonian) the signatures are flat (top-6 share 0.063--0.072, uniform 0.06), and per-eigenvector validation accuracy falls to 0.741, 0.649, 0.579, 0.517, far below the clean 0.960 already at $\delta=0.3$, where only 4 of 6400 labels change. Localization does not explain the loss (the participation ratio does not predict correctness within a strength). The per-eigenvector information about $W$ is tied to a well-defined wavenumber, and disorder destroys that structure long before it changes the invariant: fixing the gauge by changing the physics leaves a signature that mixes physics with the perturbation's layout, at a cost in accuracy. On open chains with the same disorder patterns, the local chiral marker~\cite{mondragon2014}, averaged over the 25 central cells, agrees with $W=[\Lambda>0]$ on 0.993 ($\delta=1$) and 0.975 ($\delta=2$) of the Hamiltonians with $|\Lambda|\ge0.2$ and on all of them with $|\Lambda|\ge0.8$; closer to the boundary, where the zero mode's localization length $1/|\Lambda|$ approaches the averaging window, it is a finite-size reference. Open boundaries also change the physics, but they leave a symmetry (predictions registered before the runs): the open chain starts and ends on $t_1$ bonds, so it is symmetric under the inversion $B_n\leftrightarrow A_{L-1-n}$ about its central $t_2$ bond, and every nondegenerate eigenvector is an inversion eigenstate about the chain centre (to $2\times10^{-11}$ in all 619\,648 of them); only the edge pairs of the topological phase and the flat bands stay degenerate (3\% of eigenvectors). The boundary thus fixes the offset $\beta$ by a rule, up to a sign. With a random sign on every eigenvector and a random rotation inside the remaining degenerate blocks, the signature stays sparse (top-6 share 0.57, against 0.085 for periodic chains in the same gauge) and per-eigenvector validation accuracy is 0.984 (per Hamiltonian 0.985; near the boundary 0.872, against 0.940 periodic). We had registered that the signature would sit at the inversion centre and not at the edges; it does not. It is mirror-symmetric (cosine 0.99 with its own reflection), and its six largest sites are three mirror pairs: the two end sites $B_0$ and $A_{49}$, which alone carry 0.33, the central bond $A_{24}$--$B_{25}$, and one more pair. The symmetry of the rule fixes the symmetry of the signature, not which of the equivalent sites a tree reads.

\subsection{By removing the gauge}

On $P$ the gauge is gone, and $P$ beats eigenvector ensembling at every disorder strength (per-Hamiltonian validation 0.997, 0.960, 0.882, 0.697 at $\delta=0.3$, 1, 2, 4, against 0.983, 0.890, 0.824, 0.605); the weight stays on the two nearest bonds up to $\delta=2$ (0.68 or more) and spreads at $\delta=4$ (0.26). Disorder also gives the one setting where an attribution's spatial profile has a known target. The label, $\Lambda>0$, and the summed rule on $P$ are sums over cells, so their exact attribution is uniform over cells and splits equally between the two hopping families. Every method we tested (impurity, permutation, both TreeSHAP variants) recovers the family split on $H$ (share of the $t_2$ bonds 0.45--0.58 at $\delta=1$ and 2, against 0.50 for the rule) and agrees with the others on which cells a given tree reads (median cosine 0.84--0.97; on $P$, bond-range cosines $\ge0.98$). But a single tree is local where the rule is not: on $H$ one tree puts 0.15--0.24 of its weight on one cell at $\delta=1$, on $P$ 0.28--0.62, a different cell in every training draw, while a 25-tree forest stays within 0.07 of uniform and is also more accurate (per-Hamiltonian validation on $P$ 0.994 against 0.961 at $\delta=1$, 0.965 against 0.884 at $\delta=2$), close to the summed rule. An ensemble of trees that read random cells is a crude sum over cells. As in Sec.~\ref{sec:covariance}, the locality of one model's explanation belongs to the learner, and only the average over training draws approaches the physics. One method does disagree, for a reason of its own: the forest's permutation importance on $P$ puts 0.48 ($\delta=1$) and 0.61 ($\delta=2$) of its mass on bonds longer than the two nearest, where the other methods put at most 0.25 and 0.45. The nearest-bond features are redundant across 50 cells, so permuting any one of them barely moves the forest's vote; on clean $P$, where each three-leaf tree reads one bond of a random cell, permuting any single feature flips at most one of 25 votes, and permutation importance reports a perfect model as using nothing. Permutation importance measures what a model cannot do without, not what it uses.

For neural networks the three routes to gauge independence, augmentation with random gauges, an equivariant architecture and invariant inputs, all work. The augmented MLP and the relative transformer transfer under rotation (drops 0.0005 and 0.003) and have no fibre gradient (0.004 and 0.0005), and MLPs on $P$ and on clean $H$ classify every validation Hamiltonian. Augmentation leaves a larger residue than the equivariant architecture, as predicted, but both are below 1\%; at 10\% training the augmented MLP is as accurate as one trained under random rotation (0.941 against 0.936 per eigenvector).

\subsection{Unstated gauge fixing leaks labels}

NumPy's divide-and-conquer driver returns signs that are biased near the middle of the chain in every dataset, clean or disordered ($A_{25}$: $-0.25$ in one fixed-pattern set), while \texttt{evr} shows no such bias; numbering the sites from $A_{10}$ moves the biased sites to the antipode of the first site. For the nondegenerate $k=0,\pi$ states, which carry no information on $W$ (0.50 in the random-sign and inversion gauges), these signs correlate with $W$ (NumPy: 1.00 at one of them), which adds about 0.01 to the per-eigenvector test accuracy. The sign convention also decides which of the two equivalent antipodal cells the trees prefer: within one cell of cells 0 and 25 lie 0.13 and 0.58 of the NumPy signature, but 0.37 and 0.34 with random signs. A gauge that is not stated cannot be checked for such leaks.

\section{Off-manifold attributions (A5)}
\label{sec:manifold}

The eigenvectors occupy a small part of the input space: per wavenumber, a section is one-dimensional and the full fibre two-dimensional, in 100 dimensions (maximum-likelihood intrinsic-dimension estimates 1.09--1.12 for consistent gauges and 2.00 under random rotation; Appendix~\ref{app:dimension}). Attributions that evaluate a model on perturbed inputs (permutation importance, interventional SHAP) query it almost everywhere off this manifold. Gradient $\times$ input and integrated gradients with a zero baseline follow radial paths, which also leave the data: every eigenvector has unit norm, so gradient $\times$ input, $\nabla f\cdot\psi$, is the derivative normal to the data, and the path $t\psi$ from a zero baseline runs through the interior of the unit ball, where the model was never trained (Appendix~\ref{app:geometry}).

Because the manifold is known, on-manifold Shapley values can be computed. We take the cells as players and the exact label as the model (any model that fits the data gives the same on-manifold values), and estimate the value of a coalition $S$ by the mean label of the 25 nearest reference eigenvectors in the coordinates of $S$ (60\,000 reference eigenvectors from other Hamiltonians; 300 explained eigenvectors, 10 permutations each). Before the run we derived from exact conditioning that the credit should be flat under random rotation, and in the parity gauge about cell 0 flat except for a dip at cells 0 and 25, where $\psi_B=\pm\psi_A$ makes the cell's two amplitudes redundant. Under random rotation the credit shares range over 0.0125--0.0277 (uniform 0.02, per-cell standard error about 0.0027) without structure. In the parity gauge cells 0 and 25 get 0.0091 and 0.0086, as predicted, but every fifth cell also dips (0.010--0.015), matching the aliasing distances $\gcd(m,L)\ge5$, and an even/odd alternation remains unexplained.

On-manifold Shapley values are thus gauge-covariant, like the tree signatures, but in the parity gauge their structure is the opposite of the trees': the trees peak at the inversion cell, whose amplitude does not depend on $k$ and is easy to split on, while the on-manifold values dip there, because that cell alone leaves $k$ undetermined. Two attribution methods give opposite position profiles on the same data, and neither describes the physics, which lives on the base.

The comparison extends to learned models. With the models' predictions in place of the exact label (tree, forest and 1-NN), the centred on-manifold cell profiles coincide with each other and with the exact-label profile (pairwise cosines 0.998--1.000 in the parity and random-sign gauges). Off-manifold methods separate the same learners: the tree--forest cosine is 0.895 and 0.942 for permutation importance and 0.844 and 0.929 for interventional TreeSHAP. On-manifold values query the models only on data, where all three are right on about 97\% of the eigenvectors, so they describe the data and the label rather than the learner; off-manifold values describe the learner, through its behaviour on inputs that are not eigenvectors of any Hamiltonian. Neither is wrong, but they answer different questions, and an explanation has to say which one it answers.

\emph{An on-manifold path is not enough.} For the networks, most of the input gradient points off the data: 80--95\% of $|\nabla f|^2$ is normal to the torus, in every net and gauge. Integrated gradients along a path that stays on the manifold (along the base from the nearest boundary point, at fixed $\sigma$) satisfy completeness to $8\times10^{-4}$, against 0.04 for the zero baseline, but per coordinate they do not agree better across seeds: the median cosine between two seeds' attribution vectors is 0.20 against 0.06 under random rotation and 0.76 against 0.75 in the parity gauge, where we had predicted at least 0.7 and a gain of 0.2. Integrated gradients are elementwise products of gradient and path velocity, so the normal part of the gradient, which no data constrain, enters each coordinate's credit and cancels only in the sum. Projecting the gradient on the torus's tangent plane before forming the product confirms this (predictions registered before the run): the projection leaves completeness unchanged (to $4\times10^{-14}$), the normal part is two to three times larger than the tangent part, and without it two seeds agree (median cosine 0.997 under random rotation, 0.986 in the parity gauge).

What is left is mostly geometry. Replacing the model's base derivative by a constant gives a model-free reference, which is the same for any model: the squared base direction integrated along the path. The projected attribution of the nets trained without a gauge convention coincides with it (cosine 0.997--0.999); those trained in the parity gauge and with random signs depart from it (0.94 and 0.76), and the departure is exactly their fibre term (the cosine between the base part and the full projected attribution equals the cosine with the reference to three digits in every net). On the manifold, a coordinate attribution therefore records where each coordinate lies along the path, how much the logit changes, and how much the model uses the gauge, and nothing else about the model. The seeds' agreement after projection shows that the normal part was noise, not that the projected attribution reveals the model.

Figure~\ref{fig:methods} sets the two side by side: in the inversion gauges the off-manifold methods put 0.15 (impurity), 0.18 (both TreeSHAP variants) and 0.95--0.98 (permutation) of the credit on the inversion cell, while the on-manifold values stay between 0.008 and 0.025 per cell in every gauge (uniform 0.02).

\section{The Chern insulator}
\label{sec:chern}

\emph{Model and protocol.} We use an anisotropic Qi--Wu--Zhang model~\cite{qi2006} on a periodic $L\times L$ lattice with two orbitals per site, $H(\bm k)=\bm d(\bm k)\cdot\bm\sigma$ with
\begin{equation}
\bm d(\bm k)=\big(\sin k_x,\ \sin k_y,\ m+\cos k_x+t\cos k_y\big),
\label{eq:qwz}
\end{equation}
$L=10$ (200 complex eigenvectors per Hamiltonian) and an $81\times81$ grid of $(m,t)\in[-3,3]\times[-2,2]$. The Chern number $C\in\{-1,0,1\}$ is the label; the lattice Chern number of Fukui, Hatsugai and Suzuki~\cite{fukui2005} equals it at every gapped grid point. The gauge group is larger than in SSH: $U(1)$ for each nondegenerate eigenvector and $U(d)$ for each degenerate subspace, with $d=2$ and 4 at generic points. At 431 gapped points, on lines such as $m=0$, $t=\pm1$, $|m|=|t|$ and at isolated coincidences, subspaces merge eigenvectors with different physical content; we score without them. The symmetry orbits $\{(\pm m,\pm t)\}$ share their eigenvectors up to relabeling, so splits are by orbit (A7), and the test set holds the orbits with the smallest relative gap (1008 Hamiltonians). The gauges are the solver's, a random phase per eigenvector, a Haar-random rotation in each degenerate subspace, a stated rule that makes each eigenvector a plane wave whose orbital-$a$ amplitude at an anchor site is real and positive, the same rule with the anchor moved by $(3,2)$, and plane waves times a random phase. Learners are trained on single eigenvectors, $X=(\operatorname{Re}\psi,\operatorname{Im}\psi)$, and on per-Hamiltonian inputs, with predictions registered before every run.

\emph{The unit of input (A8).} An eigenvector depends on $(m,t)$ only through $M(\bm k)=m+t\cos k_y$, a line in the parameter plane, so a single input cannot determine the label. With the sets' own regions as priors, the Bayes accuracy per eigenvector is 0.632 on validation and 0.602 near the boundary. Every learner, input and gauge stays below it: trees, forests and nearest neighbours reach 0.45--0.55, close to the Gibbs level 0.527 (the accuracy of predicting by sampling the posterior), and an MLP on four invariants per eigenvector (the line information and nothing more) reaches 0.596. Fully grown trees reproduce the label noise of ambiguous inputs instead of predicting the most probable class, a learner limit on top of the information limit. The vote of Bayes-optimal per-eigenvector predictions is not a bound on the vote of other predictors (a tree reaches 0.748 per Hamiltonian against 0.682), and averaging the MLP's class probabilities instead of voting gains 0.13. A larger unit removes the limit: on the rows of one site of the ground-state projector $P$, nearest neighbours classify every validation Hamiltonian and 0.998 near the boundary, a forest 0.996 and 0.962, and a tree 0.988 and 0.832, against 1.000 for the Fukui rule on the same $P$, a learner limit near the boundary as in SSH. The local Chern marker~\cite{bianco2011} on open lattices agrees with $C$ at all 278 grid points with relative gap $\ge0.1$.

\emph{Covariance and flatness (A1).} Moving the anchor by $(3,2)$ translates every eigenvector, and the profiles follow (cosine with the translated profile 0.997--0.999 for impurity and the tree's TreeSHAP; 0.73 for the forest's weakly structured TreeSHAP profile). Gauges whose law is invariant under translations flatten the forest's profiles (top-six share 0.061--0.072 for Haar rotations and for plane waves with a random phase; uniform 0.06), and accuracy does not drop. The complex solver is flat by itself (0.064): unlike the real driver of Sec.~\ref{sec:fixing}, it shows no positional convention.

\emph{Where learners look (A3).} In the plane-wave gauge the tree's TreeSHAP profile has its top site at the anchor, which with its four neighbours carries 0.26 of the weight. The tree's other sites, at even distances along $x$ and odd along $y$, and the projector learners' preference for the diagonal displacements $\delta=(\pm1,\pm1)$ (0.96 of a tree's importance; we had predicted the nearest displacements, which carry 0.000) were not predicted. A parity selection rule, derived after these results, accounts for both. The map $(m,t)\to(-m,-t)$ keeps $C$ and multiplies orbital-$a$ amplitudes by $(-1)^x$, and $(m,t)\to(m,-t)$ flips $C$ and multiplies them by $(-1)^y$; so features odd in $x$ are distributed alike in every class (the tree put 0.18 of its weight there against 0.50 for a uniform profile), and in $P$ the sign of $C$ is carried only by components at displacements with both coordinates odd, or both even with $\delta_y\neq0$, the nearest of which are $(\pm1,\pm1)$ (0.978 of the tree's weight is on the first kind). Where a learner can look follows from how the label's symmetries act on its inputs.

\begin{figure*}[t]
\includegraphics[width=\textwidth]{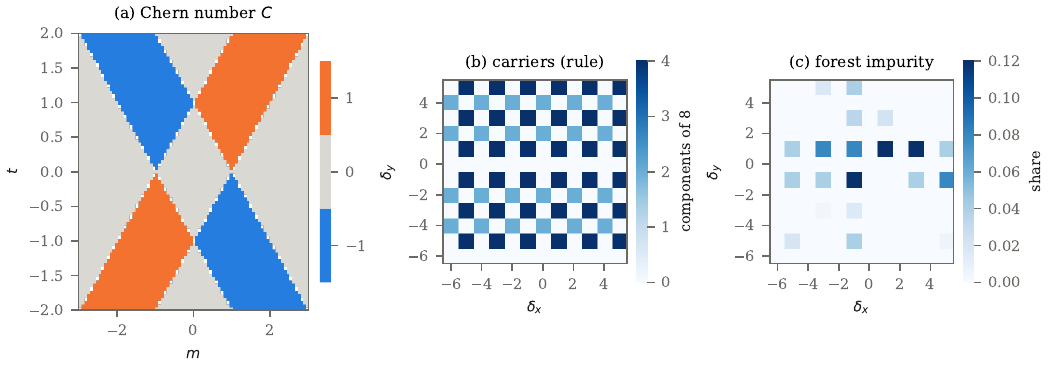}
\caption{\label{fig:qwz}The parity selection rule on QWZ. (a) Chern number on the $81\times81$ grid (gapless points blank). (b) Number of the 8 real components of the projector row $P(\bm 0,\bm\delta)$ ($L=12$) whose sign follows $\operatorname{sgn}C$, per displacement $\bm\delta$, as the rule predicts; the empirical classes are identical. Displacements with $\delta_y=6$ hold no non-constant carrier. (c) Impurity of a 25-tree forest trained on all 768 non-constant components for the sign of $C$ (10\% of orbits, round 0), summed per displacement: it lies on the rule's displacements, mostly at $\delta_y=\pm1$. Plotted by a script written with AI assistance (see the AI Use Disclosure).}
\end{figure*}

We then tested the rule as a prediction, on projector rows at $L=12$, a size no learner had seen, for the sign of $C$ on the 3200 topological grid points (registered before the runs; five rounds, 10\% training). The features that change sign between $C=+1$ and $C=-1$ are exactly the 192 of 768 non-constant features the rule names, and the sign of any one of them gives the sign of $C$ at every point. Trees and forests on all features put 0.995--1.000 of their impurity and TreeSHAP weight on them, against 0.25 for a uniform profile, and classify every validation and near-boundary point. The rule constrains single features, not sets: a feature invariant under $(m,t)\to(m,-t)$ times one invariant under $(m,t)\to(-m,t)$ carries the sign, so the 576 individually blind features determine it jointly. A forest and nearest neighbours find these products (1.000), a single tree only partly (0.76), a learner limit on an exact input. In the three-class task the tree again puts 0.96 of its weight on $\delta=(\pm1,\pm1)$, as at $L=10$ (Fig.~\ref{fig:qwz}). On graphs the same rule was predicted before training (Sec.~\ref{sec:graphs}).

\emph{Networks (A2).} An MLP on plane waves (0.581 per eigenvector), one trained on Haar-rotated inputs (0.534), and one with a fresh Haar rotation per epoch (0.575) all stay below the cap. After a fresh rotation of each validation eigenvector the plane-wave net falls to the majority-class rate (0.500) and the augmented net does not (0.578), but even the augmented net keeps only 0.888 of its predictions. As in SSH, 95--98\% of $|\nabla f|^2$ points off the data, so we measure the fibre share within the tangent space (fibre plus base): 0.13 for the augmented net, 0.25 for the plane-wave net and 0.55 for the net trained on random gauges, against 0.75--0.875 for a random direction. Training on random gauges, which gave an invariant net in SSH, here gave a net that learned neither the label nor the invariance. A fibre fraction is informative only for a net that has learned the label, and only against the random-direction value.

\emph{Fixing the gauge by the boundary or the physics (A4).} Twisted boundaries and on-site disorder split the degenerate subspaces, but the eigenvectors are complex, so a phase per eigenvector remains: the routes that removed the gauge in SSH up to signs leave $U(1)$ here. With twist angles $(\pi/2,\pi/3)$ or disorder in $m$ of strength 0.5--2 (labels from twisted-boundary Chern numbers~\cite{niu1985}), random phases give flat forest profiles (top-six share 0.062--0.082), and a stated rule for the phase still places the signature: a tree's profile moves with the anchor (cosine 0.95 with the translated profile against 0.41 untranslated on twisted boundaries; TreeSHAP 0.98 against 0.42 under disorder), with its weight on the anchor's row and column. It concentrates less than on periodic plane waves (tree top-six share 0.245 twisted and 0.126 disordered, against our registered 0.25, a failed prediction). The projector stays near exact on validation by every route (0.98--1.00 per Hamiltonian), while single eigenvectors with random phases under disorder are classified at the majority-class rate.

\section{Beyond physics: graph positional encodings}
\label{sec:graphs}

Laplacian eigenvectors used as node positional encodings have the gauge freedom of Sec.~\ref{sec:bundle}: a sign for each simple eigenvalue and an $O(d)$ rotation in each $d$-dimensional eigenspace. Graph learning handles it with sign- and basis-invariant architectures~\cite{lim2023signnet,lim2023signequivariant,huang2024stability}, canonicalization~\cite{ma2023laplacian,ma2024canonicalization} and random-sign augmentation~\cite{dwivedi2023benchmarking,kreuzer2021san}, the three routes of Sec.~\ref{sec:fixing}; continuous canonicalization is impossible in general~\cite{dym2024frames}. We found no study of what attributions on such encodings mean.

\emph{Task.} We built a node classification task with the structure of the physics cases: the label depends on a relative quantity inside an invariant object, with an exact rule. A marked anchor node $a$ defines the label $y_i=[K_{ia}>0]$ of every other node $i$, with $K=\sum_E e^{-\tau\lambda_E}\Pi_E$ the heat kernel of the normalized Laplacian restricted to the first eigenspaces $E$ (projectors $\Pi_E$, up to 8 modes cut at an eigenspace boundary, $\tau=2$). The label is gauge invariant and bilinear in the raw coordinates. The input of node $i$ is its coordinates and the anchor's on the 8 modes, and the eigenvalues (24 numbers). We used three families of 48-node graphs, 2000 each with two anchors per graph: stochastic block models and Erd\H{o}s--R\'enyi graphs (simple spectra), circulant and torus Cayley graphs (vertex-transitive, eigenspaces of dimension 2 to 25), and the latter with 1--3 edges flipped (near-degenerate). Splits are by spectrum, so isomorphic copies stay together (the vertex-transitive family holds 689 distinct spectra among 2000 graphs; A7). The gauges are the solver's, random signs, random bases, MAP canonicalization~\cite{ma2023laplacian}, and an anchor rule, the analogue of the plane-wave rule: in each eigenspace the first vector is $\Pi_E e_a/|\Pi_E e_a|$ and the others vanish at $a$. All predictions were registered before any code for learners, with three rounds per setting.

\begin{figure*}[t]
\includegraphics[width=\textwidth]{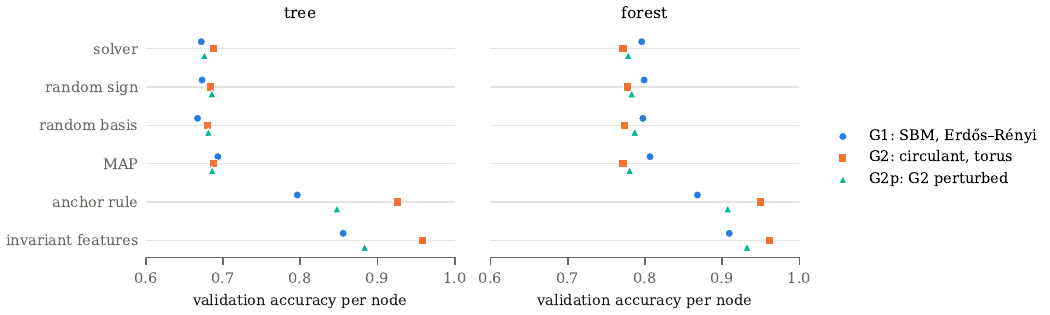}
\caption{\label{fig:graphs}Graph positional encodings: validation accuracy per node (mean of 3 rounds) of a tree and a 25-tree forest for the label $[K_{ia}>0]$, with Laplacian eigenvectors in five gauges and with invariant spectral features. Families: G1 (stochastic block model and Erd\H{o}s--R\'enyi graphs, mostly simple spectra), G2 (circulant and torus Cayley graphs, degenerate spectra) and G2p (G2 with perturbed weights). Random signs, random bases and MAP canonicalization leave the solver's accuracy unchanged; the anchor rule and the invariant features raise it, most on the symmetric graphs. Plotted by a script written with AI assistance (see the AI Use Disclosure).}
\end{figure*}

\emph{Gauge rules and randomization (A1, A4).} The anchor rule turns the bilinear label into a linear one, with weights $e^{-\tau\lambda_E}\sqrt{\Pi_E(a,a)}$ that are the same for every graph when the graph is vertex-transitive. Trees gain 0.24 over the solver's basis there (0.926 against 0.688 on held-out graphs) and 0.12 on simple spectra (Fig.~\ref{fig:graphs}). MAP leaves the solver's vectors unchanged on every eigenspace of the vertex-transitive graphs, where all nodes have the same projection onto an eigenspace and nothing singles out a direction, and its sign step fails on 18--19\% of the simple eigenvectors of the near-degenerate graphs. Random signs change nothing where the label cannot depend on them: for a sign-blind control label, the heat-kernel diagonal $K_{ii}$, accuracy moves by at most 0.002 and impurity profiles keep cosine $\ge0.996$. On symmetric graphs random bases cost what the anchor rule gains (forest 0.774 against 0.950), the solver's basis is no better than a random one (0.771), and importance follows the basis: in each two-dimensional eigenspace, the larger of the two node coordinates carries 0.92 of the eigenspace's TreeSHAP credit under the rule and 0.53 under random bases.

\emph{Zero-information coordinates.} Under the anchor rule the non-anchor vectors vanish at $a$, including every eigenvector odd under the reflection through $a$, an automorphism of every circulant and torus graph; this is the parity selection rule of Sec.~\ref{sec:chern}, here stated before training. We predicted that their node coordinates would carry at most 0.05 of the attribution; they carry 0.065--0.12. Flipping their signs changes accuracy by 0.001, so the forests do not use their signs. On a vertex-transitive graph $\Pi_E(i,i)=d/n$ at every node, so in a two-dimensional eigenspace a non-anchor coordinate has magnitude $\sqrt{d/n-u_E(i)^2}$, redundant with the anchor coordinate $u_E(i)$: no information given $u_E(i)$, some without it. Marginal attributions credit redundant features, as permutation importance did in Sec.~\ref{sec:covariance}.

\emph{Learner limits (A8).} The label is a function of the input, so the Bayes accuracy is 1, but trees in the solver's basis reach 0.672 on simple spectra; on invariant spectral features ($\Pi_E(i,a)$, $\Pi_E(i,i)$, $\Pi_E(a,a)$, $\lambda_E$) they reach 0.855 and forests 0.909. On the 20\% of held-out nodes with the smallest $|K_{ia}|$, the analogue of the near-boundary set, every tree and forest loses 0.12--0.25.

\emph{Invariance without augmentation (A2).} We predicted that the routes practitioners use for signs would not give basis invariance on symmetric graphs. They did. After a fresh Haar rotation in every degenerate eigenspace, an MLP and a graph convolutional network trained with random-sign augmentation keep 0.957 and 0.967 of their predictions, a SignNet-type network~\cite{lim2023signnet} 0.995, and an MLP augmented with random bases 0.959; the fibre fractions of the MLPs are 0.017 and 0.015, a tenth of the random-direction value 0.167 (the nets reach 0.95--0.99 on held-out graphs). After this result we guessed that random anchors on vertex-transitive graphs sample the basis orbit, since moving the anchor is an automorphism that rotates each eigenspace, and registered a test: with the anchor fixed at node 0, where NumPy's basis is nearly aligned with the node, the sign-only MLP should lose its invariance. It did not (0.955; fibre fraction 0.018). Only inputs in the anchor-rule basis reduced it (0.882; 0.066). For every other net the fraction of predictions kept under rotation equals the fraction kept under random signs (0.96--0.97), set by inputs near the decision boundary. The label depends on the inputs only through inner products inside eigenspaces, and nets that fit it closely appear to inherit that invariance whatever they were trained on; we have not tested this. The QWZ nets, which could not learn their label, were not invariant (Sec.~\ref{sec:chern}). A small orbit gradient shows that the learned function is invariant; it does not show which route produced the invariance or what the data contained.

\section{Connection to the physics}
\label{sec:physics}

The gauge structure of the explanations is the familiar gauge structure of band geometry, read at the level of single inputs.

\emph{Origin dependence.} With both sites of a cell placed at $x=n$, the Berry connection of the lower SSH band is $\mathcal A(k)=\varphi'(k)/2$ and the Zak phase is $\gamma=\oint\mathcal A\,dk=\pi W$~\cite{zak1989}. Moving the origin by $m$ cells multiplies the cell-periodic Bloch function by $e^{ikm}$, which shifts $\gamma$ by $2\pi m$, invisible modulo $2\pi$. The same factor, taken at one $k$, is the fibre rotation $\beta\to\beta+km$ by which a translation acts on every eigenvector (Sec.~\ref{sec:bundle}), and it moves position-resolved signatures rigidly (Fig.~\ref{fig:signatures}). Integrated over the Brillouin zone the factor is a gauge transformation of a quantized invariant; at a single $k$ it changes the input a learner sees. Changing the cell from $(A_n,B_n)$ to $(A_n,B_{n+1})$ maps $\gamma\to\gamma+\pi$ and $W\to1-W$: the winding number, like the bond rule of Sec.~\ref{sec:why}, is defined relative to a choice of cell, and so is any explanation phrased in terms of it.

\emph{Gauge rules as connections.} A gauge rule is a section of the bundle of Sec.~\ref{sec:bundle}. Along the ray angle $\theta$, the fibre component of a section's velocity is $-\mathcal A_\theta$, the Berry connection in the parameter direction. The parity gauge, whose section has no fibre component, is parallel transport in $\theta$; the Zak phase is the same connection integrated along $k$. A consistent gauge places the training data on one such curve per wavenumber, and a learner is constrained only along it: off the curve, along the fibre included, the model is whatever its inductive bias extends to, which is why trees trained in a consistent gauge fail when eigenvectors are rotated along the fibre (Sec.~\ref{sec:covariance}). Conversely, if the law of the gauge is invariant under translations (random rotations, random shifts), the joint law of label and input is invariant under every translation, so any population-level attribution that is equivariant under relabeling sites, such as a mutual information, a Bayes accuracy or an on-manifold Shapley value, is the same at every site. A signature is a gauge-fixed density; its gauge average is flat.

\emph{The invariant content.} On $P$ the gauge is gone, and what the learners read is the Wannier function. In the gauge of the Bloch states with sites at $x=n$, the Wannier function of cell $R$ sits on $A_R$ with weight $1/2$ and spreads over $B_{R+r}$ with amplitudes $-c_r/\sqrt2$, $c_r=L^{-1}\sum_k e^{i(\varphi(k)-kr)}$, and $P(A_n,B_{n+r})=-c_r/2$. In the thermodynamic limit $\sum_r r\,c_r^2=W$: the winding number is the mean $A\to B$ displacement of the Wannier function, and the Wannier centre sits at $R+W/2$. The bond rule $|P(A_n,B_{n+1})|>|P(A_n,B_n)|$, which the three-leaf trees on $P$ apply at one cell, says that the larger lobe of the Wannier function lies on the intercell bond. Two other gauge-invariant probes read the same fact: a segment cut between cells has two entanglement eigenvalues at $1/2$ exactly when $W=1$, the halves of the Wannier functions that straddle the cut, and the local chiral marker~\cite{mondragon2014} is twice the Wannier-centre offset, a local polarization. All three depend on the choice of cell exactly as $\gamma$ does.

\emph{The Chern obstruction.} In QWZ the plane-wave rule of Sec.~\ref{sec:chern} fixes the phase of each eigenvector by making its orbital-$a$ amplitude at the anchor real and positive. That amplitude vanishes only where $\hat{\bm d}=+\hat z$, at the time-reversal-invariant momenta with $M(\bm K)>0$, so the rule is smooth everywhere else, across phase boundaries included. The gauge-invariant relative phase $\arg(u_a\bar u_b)$ of the lower band has vortices of charge $\mp1$ at the four time-reversal-invariant momenta, and their sum over the points where $u_a$ vanishes is $C$: the obstruction to a smooth periodic gauge~\cite{marzari2012} appears as the net vorticity of the anchored rule's singularities. A per-eigenvector learner never compares eigenvectors at different $\bm k$, and the eigenvectors at those momenta carry no information on the label, so the obstruction does not constrain gauge rules for single-eigenvector inputs on a finite lattice. It constrains only quantities that connect momenta, and those, such as $P$ or the Fukui link variables~\cite{fukui2005}, are gauge invariant. The second difference from SSH is that QWZ eigenvectors are complex: twisted boundaries and disorder split the degeneracies but leave a phase per eigenvector, so changing the boundary or the physics never fixes the gauge completely (Sec.~\ref{sec:chern}).

\emph{What a correct explanation reduces to.} The label is a function on the base of the bundle. An attribution with physical content must therefore be either invariant under the gauge group or covariant under it by a stated rule; in the first case it is a function of gauge-invariant objects, which for band insulators are the projector and what is built from it: Wannier centres, link variables, entanglement spectra and local markers. This is what the learners on $P$ read: the intercell Wannier lobe in SSH, and in QWZ the displacements that the parity selection rule allows to carry the sign of $C$. Signatures on eigenvectors are explanations of the gauge rule, valid relative to it; explanations on $P$ are explanations of the physics, and they are as origin-dependent as the Zak phase and no more.

\section{Discussion}
\label{sec:discussion}

\begin{figure*}[t]
\includegraphics[width=\textwidth]{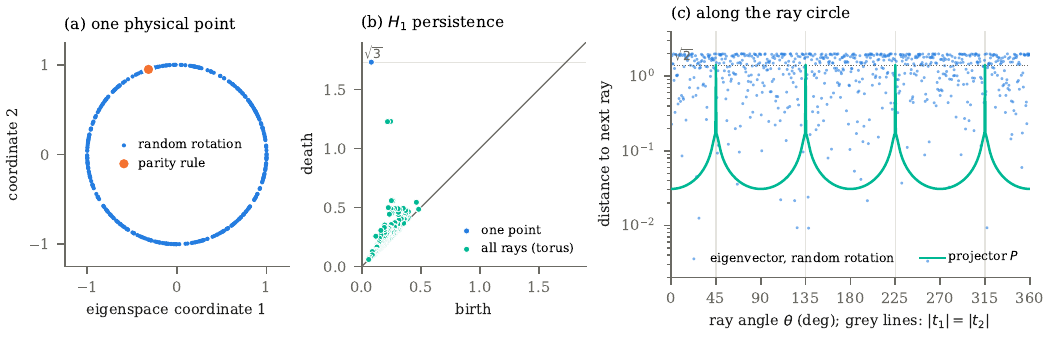}
\caption{\label{fig:topology}Data topology of SSH-1 eigenvectors ($L=50$, $q=7$, upper band). (a) One physical point ($\theta=1.2$, $W=1$): 400 random rotations of the eigenvector, in an orthonormal basis of its two-dimensional eigenspace, and the parity rule's single point. (b) $H_1$ persistence diagrams (Vietoris--Rips): one physical point under random rotation (one class, dying near $\sqrt3$) and 720 rays under random rotation (the torus, two classes). (c) Distance between consecutive rays along the ray angle $\theta$: eigenvectors under random rotation (points) carry gauge noise of order one and no feature at the phase boundaries (grey lines, $|t_1|=|t_2|$); the projector $P$ (line) changes smoothly and jumps by $\sqrt2$ at each boundary. Plotted by a script written with AI assistance (see the AI Use Disclosure).}
\end{figure*}

\emph{Data topology is not band topology (A6).} Tools that measure the shape of the input cloud see the gauge and the parametrization. Intrinsic-dimension estimates separate a gauge section from the full fibre, but the two-nearest-neighbour estimator also reads the uneven spacing of the grid's ray angles as dimension (Appendix~\ref{app:dimension}). Per eigenvector at fixed $k\neq0,\pi$, the data are continuous across the phase boundary. Persistent homology makes this explicit (Fig.~\ref{fig:topology}; Vietoris--Rips, $L=50$, $q=7$, upper band, predictions registered before the computation). At one physical point, 400 random rotations of an eigenvector fill a circle with a single $H_1$ class (lifetime 1.64--1.65, against $\sqrt3$ for a dense unit circle), while the parity rule returns one point. Over 720 rays the randomly rotated eigenvectors fill the torus of Appendix~\ref{app:geometry}, with two $H_1$ classes (lifetimes 1.01 and 0.99, the next 0.31). Neither feature is physics: the loop is the gauge orbit, and a stated rule removes it. Nor do the eigenvectors separate the phases: the nearest pair of opposite labels is 0.25 times the typical neighbour distance. The gauge-invariant projector does. Where a ray crosses $|t_1|=|t_2|$ the occupied $k=\pi$ state is replaced by an orthogonal one, so $P$ jumps by a rank-2 change of Frobenius norm $\sqrt2$ at any $L$; we find 1.425, 36 times the neighbour distance, and exactly three finite $H_0$ merges for the four arcs between crossings. The one loop $P$ does have is the parametrization, since $P(\theta+\pi)=I-P(\theta)$. Data topology sees the band topology only in invariant coordinates.

\emph{Splits and redundancy (A7).} Because eigenvectors depend only on the ray, a split by grid point places identical inputs in training and evaluation; with such a split 43\% of the test and 32\% of the validation points had their eigenvectors in training (Appendix~\ref{app:raysplit}).

\emph{Beyond physics.} The protocol needs three ingredients: a group of transformations known to leave the label unchanged, a convention that selects one representative per orbit, and, for the strongest tests, an exact rule in invariant coordinates. Physics supplies all three, but the first two are common in machine learning. Laplacian eigenvectors used as positional encodings on graphs have the same sign and basis freedom as our eigenvectors in degenerate subspaces, which has motivated sign- and basis-invariant architectures~\cite{lim2023signnet,lim2023signequivariant,wang2022peg}; principal components carry a sign freedom and, for near-equal variances, a rotation freedom; adjacency matrices and string encodings of molecules carry a node-ordering convention; point clouds and learned embeddings are defined up to rotation. In each case the convention is usually whatever a solver or canonicalizer returns, as in Ref.~\cite{holanda2020}, and the tests of A1--A5 apply unchanged: covariance under the group, flattening under a random convention with accuracy kept, the gradient's share along the orbit, transfer along orbits, and replicates over training draws. Section~\ref{sec:graphs} tests them on graphs. Natural images are a weaker case: translations and small rotations leave most labels unchanged only approximately, and conventions such as centring digits by their centre of mass are soft, so covariance tests can show that a saliency map follows a convention, but no exact rule says what it should show~\cite{adebayo2018sanity,kindermans2019unreliability,crabbe2023explanation}.

\emph{A protocol.} Our results suggest a short checklist for explainability studies on data with a known gauge freedom, in physics or not: state the gauge by rule rather than by solver; test the attribution under transformations of the gauge (translations, randomization, different solvers); explain in invariant coordinates, or use inputs invariant under the remaining freedom, such as projectors or correlation functions; compare learners with exact rules on the same input, to separate learner limits from information limits; measure use along known directions (gradients on the fibre) rather than content (probes), compare the fibre share with its random-direction value, read a small one as invariance of the learned function and not as evidence of how it was obtained, and do not take agreement between attribution methods as validation; split by the data's redundancies; state which accuracy is reported; register predictions before runs. Several items restate known cautions in a setting where they can be checked. Impurity importances favour inputs with many candidate splits~\cite{breiman2001,strobl2007}; here every input is continuous, and the gauge dependence appears equally in permutation importance and in Shapley values (Fig.~\ref{fig:methods}), so it is not that bias. Interventional Shapley values evaluate a model off the data, which has been criticized and defended~\cite{frye2021manifold,kumar2020problems,janzing2020causal}; with a known manifold and an exact label both readings can be computed, and they answer different questions: on-manifold values describe the data and the label, off-manifold values the learner (Sec.~\ref{sec:manifold}). The debate on attention as explanation~\cite{jain2019attention,wiegreffe2019attention} has the same structure as ours, since attention patterns, like signatures, can change while predictions do not. And the freedom we study is the Wannier gauge freedom~\cite{marzari2012}, read on single eigenvectors instead of on localized orbitals.

\emph{What the 2020 signatures were.} Under periodic boundaries their peak locations are gauge-fixed: a consequence of A1, set by the solver's basis convention, not a property of the physical lattice.

Two extensions are left for future work. In disordered SSH-1 the exact rule is a perceptron with weights $\pm1$ in the inputs $\ln|t_{1,n}|$ and $\ln|t_{2,n}|$, so learning curves can be compared with teacher--student theory. Thermal states $\rho_T=[1+e^{H/T}]^{-1}$, of which $P$ is the $T\to0$ limit, are gauge-invariant inputs whose mixed-state topology can be probed.

\section*{Conflicts of Interest}
The authors declare no conflicts of interest.

\section*{AI Use Disclosure}
This work used Claude Code, an AI coding agent developed by Anthropic (version 2.1.358 at the time of submission), running the model Claude Opus 5.5 (\texttt{claude-opus-5-5}). Its use was substantive. It wrote and ran the code for data generation, gauge transformations, learners, attribution methods and every table and figure; it carried out derivations and calculations and checked them numerically; it proposed experiments, drafted the predictions registered for them, and helped interpret the results; it searched and synthesized the literature; and it drafted and revised the text, including scientific claims and conclusions. The authors set the research questions and directed each step. Each prediction was written down with its date and approved by the authors before the code that tested it was written or run, and results were scored against the predictions as registered. The output was verified in four ways: by a test suite for the code; by numerical checks of each derived result against an independent computation; by comparison with exact rules that give the correct label for every input; and by checking each reference against its arXiv record or DOI. The authors take full responsibility for the content of this paper.

\appendix

\section{A longer-range model (SSH-2)}
\label{app:ssh2}

As a second one-dimensional model with larger winding numbers we use the SSH-2 chain of Ref.~\cite{holanda2020}, generated with our own code: intra- and inter-cell hoppings fixed to 1, plus longer-range hoppings $t_1$ ($A_n\to B_{n+1}$) and $t_2$ ($B_n\to A_{n+2}$), so that
\begin{equation}
h(k)=1+e^{-ik}+t_1e^{ik}+t_2e^{-2ik},
\end{equation}
with $W=-1,0,1,2$ in four regions of the $81\times81$ grid on $[-2,2]^2$ ($L=50$, periodic; 6380 gapped points, 181 gapless points excluded) [Fig.~\ref{fig:phase}(b)]. SSH-2 eigenvectors do not depend on a ray, so sets are split by grid point; the test set is the 1014 points of smallest gap, and a 25-tree forest is trained on half the remaining pool, as in the original protocol. Predictions were registered before training; 5 rounds per gauge. We do not compare with the 2020 SSH-2 results.

\emph{Information limit.} An eigenvector of a $\pm k$ pair ($k\neq0,\pi$) fixes only the direction of $h(k)$ up to sign, which is one linear equation in $(t_1,t_2)$, whatever the gauge; the $k=0,\pi$ states fix nothing. The best accuracy per eigenvector under a uniform prior on the square is therefore 0.55. The forest reaches 0.566 on validation per eigenvector under the parity rule and 0.619 under random rotation, against a prior majority of 0.30, and the per-Hamiltonian validation accuracy after ensembling is 0.78 and 0.80 (test 0.70 and 0.65). As for SSH-1, the unit of input carries less than the label needs (A8). A forest on the gauge-invariant bilinears $(c,p,q)$ of each eigenvector, which fix $|k|$ and $\varphi(k)$ modulo $\pi$, gives the same accuracy under both gauges to within $5\times10^{-4}$ (0.563 per eigenvector, 0.78 per Hamiltonian), below the 0.60 we had predicted. On validation the raw eigenvectors under random rotation do better (0.619), on the near-boundary test worse (0.408 against 0.458). A check made afterwards finds the raw forest's advantage spread evenly over wavenumbers and larger where a point's grid neighbours were in training; this suggested interpolation on the discrete grid rather than information the invariants lack. We then registered a test: holding out whole $9\times9$ blocks of grid points raises the median distance from a validation point to the nearest training point from 1 to 3 grid spacings, and should shrink the gap to at most 40\%. It shrank to 53\% (0.056 to 0.030); raw accuracy fell about twice as fast as invariant accuracy, and per Hamiltonian the two became equal (0.73). A second registered test rejected interpolation as the explanation: among validation points two to five grid spacings from any training point, the raw advantage is still 0.028, against a predicted $\leq0.015$, and it is 0.040 for adjacent points. The narrowing comes from the block design as a whole, not from distance to the nearest training point. Since one eigenvector carries no more than $(c,p,q)$, the remaining advantage of about 0.03 per eigenvector must come from the learner; axis-aligned splits on 100 raw coordinates against three nonlinear invariants are a candidate (A3), which we have not tested. Per Hamiltonian the two inputs are equal.

\emph{The invariant input.} The ground-state projector removes the limit: its $A$--$B$ block is translation invariant, and the discrete winding of $h(k)/|h(k)|$ read from it on the 50 momenta equals $W$ at every gapped grid point. A forest on one row of it, $P(A_0,B_r)$ with $r=0,\dots,49$, classifies the validation set perfectly and the near-boundary test set at 0.96, against 0.87 for a forest on the parameters $(t_1,t_2)$ themselves. Its importance is not confined to the hopping ranges $r=-2,\dots,1$ (share 0.41, against a predicted $\geq0.6$): ranges 2 and $-3$ also matter, since $h/|h|$ has longer-range Fourier components than $h$.

\emph{The signature follows the gauge.} Under the parity rule about cell~0 the top six sites are 2, 0, 98, 4, 50 and 6; about cell~10 they are 22, 20, 18, 24, 26 and 70, the same pattern moved by 20 sites, and the two signatures agree to a cosine of 0.999 after the shift. Random rotation flattens the signature (relative spread 0.024). Two registered predictions failed: the top-six share under parity is 0.16, not $\geq0.30$, and the unshifted cosine is already 0.88, so the shift raises it by only 0.12, not $\geq0.2$. Inspected afterwards, the parity signature puts 74\% of its weight on the $A$ sublattice, a background that is the same in every cell; with the mean of each sublattice removed, the cosine is 0.991 after the shift and $-0.20$ without it. The SSH-2 signature is thus a translation-invariant sublattice background plus a sparse part tied to the parity centre, and only the latter carries the gauge; our thresholds, set from the sparser SSH-1 signature, did not anticipate the background.

\section{Geometry of the eigenvector data}
\label{app:geometry}

\emph{Wavenumber blocks.} For $q=1,\dots,L/2-1$ let $V_q\subset\mathbb R^{2L}$ be spanned by $\cos(kn)$ and $\sin(kn)$ on the $A$ sites and the same on the $B$ sites, $k=2\pi q/L$; let $V_0$ and $V_{L/2}$ be spanned by the constant and the alternating vector on each sublattice. A discrete Fourier transform per sublattice gives the orthogonal decomposition $\mathbb R^{2L}=V_0\oplus V_{L/2}\oplus\bigoplus_{q}V_q$. By Eq.~\eqref{eq:standing}, every eigenvector with wavenumber $q$ lies in $V_q$, whatever the ray, the band and the gauge.

\emph{The torus.} Identify $V_q\cong\mathbb C^2$ by $z_s=(2/\sqrt L)\sum_n\psi_s(n)e^{-ikn}$, so that $\psi_s(n)=|z_s|\cos(kn+\alpha_s)/\sqrt L$ with $\alpha_s=\arg z_s$, $s=A,B$. Eigenvectors have $|z_A|=|z_B|=1$ and, by Eq.~\eqref{eq:standing}, $\alpha_A=\beta$ and $\alpha_B=\beta-\varphi(k)+\pi[\epsilon=-1]$. As the ray angle $\theta$ runs over the circle ($t_1=r\cos\theta$, $t_2=r\sin\theta$), $h(k)/r=\cos\theta+\sin\theta\,e^{ik}$ winds once around zero for $k\neq0,\pi$, so $\varphi$ takes every value. The eigenvectors at wavenumber $q$, over all rays, bands and gauges, therefore fill the torus $|z_A|=|z_B|=1$. It is flat: the coordinates $(\alpha_A,\alpha_B)$ are orthogonal, with $\|\partial_{\alpha_s}\psi\|=1/\sqrt2$.

\emph{Fibre, base and label.} Let $\sigma=\alpha_A+\alpha_B$ and $\Delta=\alpha_A-\alpha_B=\varphi+\pi[\epsilon=-1]$. A rotation inside the $\pm k$ pair shifts $\beta$, hence $\sigma$, at fixed $\Delta$: the fibre is the diagonal direction, with unit tangent $\hat e_\sigma\propto(\partial_{\alpha_A}+\partial_{\alpha_B})\psi$, and the base the anti-diagonal, $\hat e_\Delta\propto(\partial_{\alpha_A}-\partial_{\alpha_B})\psi$, orthogonal to it. Since $t_2/t_1=\sin\varphi/\sin(k-\varphi)$, the label is
\begin{equation}
W=1\iff|\sin\Delta|>|\sin(k-\Delta)|,
\label{eq:stripes}
\end{equation}
a function of $\Delta$ alone that changes on the lines $\Delta=k/2+j\pi/2$: on each torus the two classes are stripes parallel to the fibre (Fig.~\ref{fig:bundle}), and the gradient of any exact rule is along $\hat e_\Delta$.

\emph{Sections and the Berry connection.} A gauge rule fixes $\beta$ as a function of the base point, a section. Inversion eigenstates about cell $c$ satisfy $\psi_B(c-m)=\pm\psi_A(c+m)$ for all $m$, which by Eq.~\eqref{eq:standing} requires $\beta=\varphi/2-kc+j\pi/2$; then $\sigma=-2kc$ modulo $\pi$ does not depend on the ray, and the inversion gauge is the horizontal section of Fig.~\ref{fig:bundle}. Along the ray angle, a section's velocity has fibre component $\beta'(\theta)-\varphi_\theta/2$. For the Bloch state $e^{i\beta}(1,\epsilon e^{-i\varphi})/\sqrt2$, the Berry connection in the parameter direction is $\mathcal A_\theta=i\langle u|\partial_\theta u\rangle=-\beta'+\varphi_\theta/2$, so the fibre component is $-\mathcal A_\theta$, and the inversion gauge is parallel transport in $\theta$. A translation by $m$ cells, $\psi(n)\to\psi(n+m)$, shifts $\beta\to\beta+km$, a discrete subgroup of the fibre with $L/\gcd(q,L)$ points per orbit.

\emph{Gradients.} At a data point, the gradient of a model $f$ splits into a base part (along $\hat e_\Delta$), a fibre part (along $\hat e_\sigma$) and a normal part, which includes the radial direction $\psi$ itself, the amplitude imbalance $|z_A|\neq|z_B|$ inside $V_q$, and all other blocks. Gradient $\times$ input is $\sum_i\psi_i\partial_if=\nabla f\cdot\psi$, the derivative along the radial direction, which is normal to the data because every eigenvector has unit norm; integrated gradients from a zero baseline follow the radial path $t\psi$, $t\in[0,1]$, through the interior of the unit ball.

\section{Detailed results}
\label{app:tables}

\emph{Lattice sizes.} The mechanism of Sec.~\ref{sec:fixing} was worked out at 50 cells. Before generating any other data we registered six predictions for chains of 51, 70, 90 and 110 cells and ran the full protocol (100 rounds, all sites) in the NumPy gauge and in the inversion gauge about cell 0 (Table~\ref{tab:sizes}). The accuracies barely change with size (per-eigenvector validation 0.970--0.977 and per-Hamiltonian test 0.980--1.000 in the NumPy gauge; 0.962--0.973 and 0.954--0.983 in the inversion gauge). The predictions were registered, and first scored, with an earlier split by grid point; with the ray split all six hold. NumPy anchors its basis at $A_0$ at every size. For even $L$ the two largest peaks sit at $A_{L/2}$ and $B_{L/2+1}$; for $L=51$ the antipodal peak is gone and the weight returns to $A_0$, $B_0$, $B_1$. In the inversion gauge the blind partners move with the divisors of $L$ (multiples of 7 at $L=70$, 9 at 90, 11 at 110, 17 at 51), and every one of the seven largest secondary peaks at every $L$ is a partner with $\gcd(m,L)\le2$. Two results were not predicted: distances with $\gcd(m,L)=3$ are nearly as blind (0.74--0.75) as those with $\gcd\ge5$, and the order among good partners is not set by their accuracy (the best partner, at $m\approx L/4$, comes fourth to eighth), which reflects how trees break ties.

\begin{table}[b]
\caption{Lattice-size check, all-site features. NumPy gauge: the two largest peaks and the share of importance within one cell of cell $L/2$ (in brackets, the share a flat signature would give) and of cell 0. Inversion gauge about cell 0: per-eigenvector accuracy of a tree on $A_0$ alone, and the mean two-site accuracy $(A_0,A_m)$ for $\gcd(m,L)\le 2$ and for the blind distances, $\gcd(m,L)\ge5$ (probe trees on disjoint rays).}
\label{tab:sizes}
\begin{ruledtabular}
\begin{tabular}{lcccccc}
 & \multicolumn{3}{c}{NumPy} & \multicolumn{3}{c}{Inversion about cell 0}\\
$L$ & top peaks & near $L/2$ & near 0 & $A_0$ & $\gcd\le2$ & $\gcd\ge5$\\
\hline
50 & $B_{26}$, $A_{25}$ & 0.58 (0.06) & 0.13 & 0.65 & 0.91--0.96 & 0.63--0.69\\
51 & $A_{0}$, $B_{0}$ & 0.09 (0.08) & 0.63 & 0.64 & 0.93 & 0.62\\
70 & $B_{36}$, $A_{35}$ & 0.63 (0.04) & 0.11 & 0.66 & 0.90--0.96 & 0.62--0.70\\
90 & $B_{46}$, $A_{45}$ & 0.68 (0.03) & 0.12 & 0.66 & 0.90--0.96 & 0.63--0.75\\
110 & $B_{56}$, $A_{55}$ & 0.68 (0.03) & 0.10 & 0.66 & 0.89--0.95 & 0.62--0.70\\
\end{tabular}
\end{ruledtabular}
\end{table}

\emph{A blind feature subset.} Any linear feature of an eigenvector in the $\pm k$ subspace has the form $f=|c(k,\varphi)|\cos[\beta+\arg c(k,\varphi)]$, so its information content depends on the gauge rule $\beta(k,\varphi)$. The four-component DST subset $X^s_\mathcal{O}$ of Ref.~\cite{holanda2020}, $n\in\mathcal{O}=\{0,18,28,30\}$, consists of odd DST frequencies that vanish identically for $q = 3,5,\dots,17,23,25$, i.e., on 38 of the 100 eigenvectors of every Hamiltonian, in any gauge. The tree must give these zero vectors a single label, so the Hamiltonians of the other phase need more than 50 correct votes from their 62 visible eigenvectors, and the gauge decides whether they get them: per-Hamiltonian validation accuracy over 100 rounds is 0.50 under random rotation, 0.64--0.83 for the three solvers, and 0.985 in the inversion gauge. The DST features of Ref.~\cite{holanda2020} are, for an eigenvector $x$ of $N=2L$ sites ordered $A_0,B_0,A_1,\dots$, $f_n=2\sum_{j=1}^{L-1}x_j\sin(\pi\nu j/L)$ with $\nu=n+1$, $n=0,\dots,L-2$ (a DST-I of $x_1,\dots,x_{L-1}$); the DCT features are the DCT-I of $x_0,\dots,x_L$. For odd $\nu$, $f_n$ vanishes on the whole block $V_q$ (Appendix~\ref{app:geometry}) whenever $q$ is odd and $\nu\not\equiv\pm q\pmod L$: on $V_q$, $f_n$ is a combination of sums $\sum_{m=0}^{L/2-1}e^{2\pi i s m/L}$ with $s=\nu\pm q$, and for even $s$ these run over whole periods and vanish unless $s\equiv0\pmod L$. For $\nu=1,19,29,31$ the exceptions are $q=1$, 19 and 21, which leaves $q=3,\dots,17,23,25$: nine degenerate pairs of four eigenvectors and the two states at $k=\pi$, 38 in all (checked numerically on random vectors of each block and on Hamiltonians under random rotation).

\emph{How much of the chain a tree needs.} Under random rotation, trees on a window of $w$ consecutive cells reach the accuracy of the full chain from $w=2$ on (Table~\ref{tab:windows}): one cell gives 0.602, two cells 0.909, and wider windows add at most 0.010. The position of the window does not matter (cells 0 and 12 agree to 0.001 at every $w$). In the inversion gauge about cell 0, one cell does matter: cell 0 gives 0.693 and cell 12 gives 0.953. The inversion maps $A_0\leftrightarrow B_0$, so every inversion eigenstate has $\psi_B(0)=\pm\psi_A(0)$ and the pair shows the parity and $|\cos(\varphi/2)|$ or $|\sin(\varphi/2)|$, but not $k$. From $w=2$ on both positions give 0.948--0.962. Single-eigenvector information is complete in every gauge; the gauge decides how the trees read it. In a consistent gauge the trees' errors are unrelated to the invariant margin (mean margin percentile of the errors 0.57--0.59); under random rotation they concentrate where it is small (0.347; error rates by margin quartile, smallest first, 0.136, 0.050, 0.035, 0.033).

\begin{table}[b]
\caption{Per-eigenvector validation accuracy of trees on windows of $w$ cells starting at cell $c_0$, under random rotation and in the inversion gauge about cell 0 (SSH-1, 50 cells, 20 rounds; full chain: 0.910 under random rotation, 0.963 in the inversion gauge).}
\label{tab:windows}
\begin{ruledtabular}
\begin{tabular}{lcccccc}
$w$ & 1 & 2 & 3 & 5 & 10 & 25\\
\hline
rotation, $c_0=0$ & 0.602 & 0.909 & 0.919 & 0.919 & 0.917 & 0.915\\
inversion, $c_0=0$ & 0.693 & \multicolumn{5}{c}{0.948--0.962}\\
inversion, $c_0=12$ & 0.953 & \multicolumn{5}{c}{0.948--0.962}\\
\end{tabular}
\end{ruledtabular}
\end{table}

\emph{Votes are averages, not Brillouin-zone sums.} One might expect the per-Hamiltonian vote to sharpen with $L$ like a discretized winding integral. It does not: the logistic width of the mean vote against $\ln|t_2/t_1|$ on the test rays is 0.090, 0.095, 0.087, 0.086, 0.084 at $L=50$, 51, 70, 90, 110 in the NumPy gauge and 0.095--0.088 in the inversion gauge, a ratio $w(110)/w(50)=0.93$, against 0.45 for a discretized integral. The mean deviation of the vote from the exact label falls from 0.255 to 0.244, that of the discretized winding from 0.066 to 0.007. The vote averages independent per-eigenvector estimates.

\emph{Disorder.} Table~\ref{tab:disorder} collects the per-Hamiltonian results with chiral bond disorder (fresh pattern per Hamiltonian, random signs, 100 rounds). Disorder removes the per-eigenvector information long before it changes the labels: at $\delta=0.3$, where 4 labels change, per-eigenvector validation accuracy drops from 0.960 to 0.741 (0.649, 0.579, 0.517 at $\delta=1$, 2, 4), and the signatures are flat at every strength (top-6 share 0.063--0.072). Localization does not explain the loss: the median participation ratio falls from 2/3 (clean) to 0.29, 0.069, 0.046 and 0.038, but its rank correlation with correctness is 0.045, $-0.115$, $-0.023$, 0.001. $P$ beats the eigenvector ensemble at every strength; nearest neighbours on $P$ beat trees on $P$ near the boundary by 0.06--0.13, and both stay below the summed rule, which is exact on $P$ up to the finite-size error of the disordered label.

\begin{table*}[t]
\caption{SSH-1 with chiral bond disorder of strength $\delta$ (50 cells; clean row: random signs). Per-Hamiltonian accuracy, validation / near-boundary test (test set: smallest disordered margin; clean, smallest relative gap). $X$: eigenvector trees ensembled per Hamiltonian; $P$, $H$: one input per Hamiltonian. The summed rule on $P$ (pool accuracy) is an exact function of the input.}
\label{tab:disorder}
\begin{ruledtabular}
\begin{tabular}{lcccccc}
$\delta$ & labels changed & $X$ tree & $P$ tree & $H$ tree & $P$ 1-NN & $P$ summed rule\\
\hline
0 & --- & 0.984 / 0.988 & 1.000 / 1.000 & 0.973 / 0.668 & 1.000 / 1.000 & 1.000\\
0.3 & 0.1\% & 0.983 / 0.779 & 0.997 / 0.887 & 0.935 / 0.645 & 1.000 / 0.995 & 1.000\\
1 & 1.9\% & 0.890 / 0.740 & 0.960 / 0.822 & 0.861 / 0.687 & 0.996 / 0.952 & 0.999\\
2 & 6.9\% & 0.824 / 0.705 & 0.882 / 0.761 & 0.770 / 0.658 & 0.961 / 0.862 & 0.984\\
4 & 22.3\% & 0.605 / 0.571 & 0.697 / 0.641 & 0.650 / 0.589 & 0.803 / 0.697 & 0.910\\
\end{tabular}
\end{ruledtabular}
\end{table*}

\emph{Difficulty curves, as registered.} None of the four registered groups of E10 predictions (Fig.~\ref{fig:difficulty}) holds in full: D1--D3 fail on part of their clauses, and D4 holds in three of its four cases. On clean data (D1), every input and learner is perfect beyond $|\Lambda|=0.2$ at 10\% training except the $H$ tree (0.948 in the first such bin), the only clean input whose boundary is diagonal in its raw coordinates; and the $P$ tree reaches 0.890 rather than 0.9 with about 30 training Hamiltonians. The distance $|\Lambda|_{1/2}$ at which accuracy reaches 0.75 (D2) does not grow monotonically with $\delta$ for the eigenvector and $H$ trees, because a single bin sits at the threshold; the curves themselves fall with $\delta$ at fixed $|\Lambda|$ for every learner but one bin of the $H$ tree. The claim that the $H$ tree reads one cell under disorder (D3) fails at every strength on one clause: at $\delta=1$ and 2 its accuracy follows the one-cell rule bin by bin (within 0.031) but still gains 0.033 from 10\% to 50\% training, and at $\delta=4$ it beats the one-cell rule by up to 0.10. The comparison with the summed rules (D4) holds for $H$ at both strengths and for $P$ at $\delta=4$, and fails for $P$ at $\delta=2$, where the gap is only 0.025.

\emph{Nearest neighbours.} A local, rotation-invariant learner removes most of the trees' near-boundary loss on clean data: 1-NN on $H$ reaches 0.994 / 0.920 (tree 0.973 / 0.668), and on the two-site inversion-gauge plane $(\psi_A(0),\psi_A(12))$ it reaches 0.969 near the boundary (tree 0.732, exact rule 1.000). The trees' loss is mostly axis alignment, a staircase approximation of a diagonal boundary; the remaining 0.08 on $H$ is extrapolation into the unsampled wedge near the boundary. Under disorder the gap between nearest neighbours and the summed rule grows with $\delta$ as the intrinsic dimension of $P$ grows (Appendix~\ref{app:dimension}).

\section{Intrinsic dimension}
\label{app:dimension}

The bundle picture predicts the dimension of the data: one for a section (one point per ray and band at each wavenumber), two when the gauge fills the fibre, one for clean $P$. We registered these predictions for the TwoNN estimator~\cite{facco2017twonn}, with the Levina--Bickel maximum-likelihood estimator~\cite{levina2004mle} as secondary, per wavenumber $q$ and band (Table~\ref{tab:dimension}). As registered, the test fails: TwoNN gives 1.83--2.48 for the consistent gauges and 2.48 for clean $P$.

The cause is the sampling of the base, not the geometry. The ray angles $\arctan(t_2/t_1)$ of a square grid are Farey-like: gaps between neighbouring angles vary by a factor of about 150. TwoNN reads only the ratio of second to first neighbour distances and turns that spread into dimension. A circle sampled at the 3912 distinct ray angles of the grid, embedded in 100 dimensions, gives TwoNN 2.480 and MLE 1.114; at 3912 uniform random angles it gives 1.051 and 1.004 (a check on synthetic data, run after scoring). Every set indexed by the ray alone carries this artefact, parity and $P$ exactly. Random rotation adds an independent uniform angle per point, which breaks the lattice structure, so its 2.0 is honest. The MLE, whose larger neighbourhoods average over the gaps, separates sections (1.09--1.12) from the fibre (2.00), as the bundle picture says.

Two registered clauses were wrong as stated. The control at $q=0$ and $q=L/2$ leaves four distinct points per band (two in the inversion gauge): those standing waves depend only on the signs of $t_1\pm t_2$, so the prediction should have been a finite set. And the solver gauges are not exact sections: the solver does not return the same eigenvector for $H$ and $cH$ on a ray, so their sets hold 8400--9200 distinct points per $(q,\text{band})$ against about 7800 for a section. With disorder the dimension grows (TwoNN on $P$ 23.6, 28.0, 34.1, 53.9 at $\delta=0.3$, 1, 2, 4), which is the scale on which nearest neighbours lose ground to the summed rule (Appendix~\ref{app:tables}).

\begin{table}[b]
\caption{Intrinsic dimension (median over $q=1,\dots,24$ and both bands; SSH-1, 50 cells, clean). MLE with $k=10$--20 neighbours; in brackets, $k=50$--100. Prediction from the bundle picture: 1 for sections and $P$, 2 for random rotation.}
\label{tab:dimension}
\begin{ruledtabular}
\begin{tabular}{lcc}
data & TwoNN & MLE\\
\hline
eigenvectors, NumPy & 1.99 & 1.09\\
eigenvectors, random signs & 1.83 & 1.09\\
eigenvectors, inversion gauge & 2.48 & 1.12\\
eigenvectors, random rotation & 2.01 & 2.00\\
$P$ & 2.48 & 1.12 (1.02)\\
$H$ & --- & 2.60 (2.08)\\
circle at the grid's ray angles & 2.480 & 1.114\\
circle at uniform random angles & 1.051 & 1.004\\
\end{tabular}
\end{ruledtabular}
\end{table}

\section{The ray-split audit}
\label{app:raysplit}

SSH-1 eigenvectors depend only on the ray of $(t_1,t_2)$: $H$ and $cH$ share eigenvectors for every $c\neq0$. The 6400 gapped points of the $81\times81$ grid therefore hold only 1958 distinct sets of eigenvectors. A split by grid point, the protocol of Ref.~\cite{holanda2020} as we first implemented it, puts the same inputs in training and evaluation: 43\% of the near-boundary test points and 32\% of the validation points had their eigenvectors in the training set. All SSH-1 results in this paper use splits into unions of whole rays (for QWZ, whole symmetry orbits $\{(\pm m,\pm t)\}$).

With the ray split, accuracies drop by the amount of the leak: in the NumPy gauge, per-eigenvector validation falls from 0.989 to 0.970, per-eigenvector test from 0.879 to 0.755, and per-Hamiltonian validation from 1.000 to 0.984 (test stays at 1.000). The signatures barely move (cosine between the two protocols 0.93--1.00, top-6 shares within 0.05). The per-Hamiltonian validation ceiling of 0.984 holds in every gauge but random rotation (0.995). Its cause is a single ray: exactly 80 validation points get the wrong majority, all on one flat-band ray ($t_1=0$ or $t_2=0$, 80 points each), where every eigenvalue is degenerate across $k$ and the eigenvectors carry no information on $W$. When that ray is not in training, the trees label it wrongly. On the exact invariants of Sec.~\ref{sec:why} the same ray is classified correctly, since every eigenvector on it is a superposition of dimers on one kind of bond.

\section{Gauge rules, solvers and reproducibility}
\label{app:code}

\emph{Gauge rules.} Every gauge maps one valid eigenbasis to another: eigenvalues, their order and the eigenspaces are unchanged. Eigenspaces are the blocks of eigenvalues equal to within $10^{-8}$.
\begin{itemize}
\item \emph{Random sign}: an independent sign per eigenvector. \emph{Random phase} (QWZ): an independent uniform phase.
\item \emph{Random rotation}: a Haar-random $O(d)$ (QWZ: $U(d)$) rotation within each $d$-dimensional eigenspace, independently per Hamiltonian; it includes random signs.
\item \emph{Shift} by $m$ cells: every eigenvector translated by $m$ cells (periodic chains). \emph{Random shift}: an independent random translation per Hamiltonian.
\item \emph{Anchor} at site $s$: within each eigenspace, Gram--Schmidt on the projections of the site vectors $e_s,e_{s+1},\dots$ (cyclic), each basis vector made positive (QWZ: real positive) on the site that generated it; residuals below $10^{-6}$ count as zero.
\item \emph{Inversion} about cell $c$: within each eigenspace, eigenstates of the inversion $A_{c+m}\leftrightarrow B_{c-m}$, with ties and signs resolved by the anchor rule starting at $A_c$.
\item \emph{Plane wave} (QWZ): within each eigenspace, simultaneous eigenvectors of the lattice translations, ordered by momentum, each made real positive at the anchor site, or at the next site where that component vanishes.
\end{itemize}
The complete rules (anchor, inversion, plane wave) return the same eigenvectors whatever basis the solver returned, so results in them do not depend on the LAPACK driver; the tests check this.

\emph{Solvers.} The solver's default basis is not a rule. We compared NumPy's default (\texttt{syevd}) with SciPy's \texttt{ev}, \texttt{evd}, \texttt{evr} and \texttt{evx} drivers. Their signatures differ (Fig.~\ref{fig:signatures}), and their signs for the nondegenerate $k=0,\pi$ states follow $W$ across the boundary, a label leak of about 0.01 per eigenvector (Sec.~\ref{sec:fixing}). Solver-default eigenvectors also depend on the LAPACK build and CPU: on a new machine we regenerate the data and check that round 0 of the reference protocol matches the stored state exactly.

\emph{Software.} Python 3.13 with NumPy 2.5.5, SciPy 1.18.1 (both on OpenBLAS 0.3.34 via \texttt{scipy-openblas}), scikit-learn 1.9.1, shap 0.54.1, PyTorch 2.15.0 (CPU) and Matplotlib 3.9.2, pinned in the lock file of the code repository. All runs use single-threaded BLAS and parallelize across independent runs. Datasets are generated by one script from the model, grid, boundary, solver driver and disorder options; gauge variants are derived from them by the rules above and stored, never recomputed implicitly. One script produces each table and figure. The code, the tests, the numerical checks of the closed-form results and small summaries of every run, from which all figures can be redrawn, are at \url{https://github.com/linneuholanda/gauge-explainability-topological-phases}; its README maps each figure and table to the command that produces it.

\emph{Registered predictions.} For each experiment, predictions were written into a dated working log before the code that tests them was written or run. The file \texttt{PREDICTIONS.md} in the code repository quotes each registration and its scored outcome, failures included. Smoke tests were run on scratch output and inspected for timings, memory and file structure only. Where we report a prediction as failed, it was scored as registered; diagnoses found afterwards are labelled post hoc.

\bibliography{refs}

\end{document}